\documentclass[11pt,letterpaper]{article}
\usepackage[utf8]{inputenc}
\usepackage[T1]{fontenc}
\usepackage{mathptmx}
\usepackage{textcomp}
\usepackage[margin=1in]{geometry}
\usepackage{setspace}
\usepackage{array,longtable,colortbl}
\usepackage{microtype}
\usepackage[hidelinks]{hyperref}
\usepackage{latexml}
\newlength{\tw}
\iflatexml\fi
\newenvironment{references}{\begin{list}{}{\setlength{\leftmargin}{0.5in}\setlength{\itemindent}{-0.5in}\setlength{\labelwidth}{0pt}\setlength{\labelsep}{0pt}\setlength{\itemsep}{2pt}\setlength{\parsep}{0pt}}}{\end{list}}

\begin{document}

\iflatexml
\title{Defending Authority When Artifacts No Longer Certify Expertise:\\[0.2em] Occupational Credentialing after Generative AI}
\maketitle
\else
\begin{center}
{\Large\bfseries Defending Authority When Artifacts No Longer Certify Expertise:\\[0.2em] Occupational Credentialing after Generative AI\par}
\end{center}
\fi

\begin{center}
{\large Qing Xiao\textsuperscript{1*\textdagger}, Hancheng Cao\textsuperscript{2*\textdagger}, Arvind Karunakaran\textsuperscript{3}\par}
\vspace{0.6em}
{\small
\textsuperscript{1}Human-Computer Interaction Institute, Carnegie Mellon University\\
\textsuperscript{2}Goizueta Business School, Emory University\\
\textsuperscript{3}Department of Management Science and Engineering, Stanford University\par
\vspace{0.5em}
\textsuperscript{*}These authors contributed equally to this work.\\
\textsuperscript{\textdagger}Corresponding authors: \href{mailto:qingx@andrew.cmu.edu}{qingx@andrew.cmu.edu} (Qing Xiao); \href{mailto:hancheng.cao@emory.edu}{hancheng.cao@emory.edu} (Hancheng Cao)\par}
\end{center}

\begin{center}
{\small\textbf{Abstract}}
\end{center}
\vspace{-0.6em}
\iflatexml
\noindent Occupational authority rests on expertise and on the capacity to make it recognizable to the audiences that grant deference. For knowledge occupations, recognition has long depended partly on artifacts of skilled labor, which audiences read as evidence of competence. Generative AI (GenAI) makes plausible versions of such artifacts cheap to produce, shifting the burden of proof from the output to the process behind it. Drawing on 120 interviews from 2023 and 2025 with software engineers, UX designers, and journalists, we examine how occupational members respond when artifacts become less reliable signals of expertise. Participants in all three occupations described GenAI as reaching the same point: artifact production. Because artifacts had served as evidence differently in each occupation, members emphasized distinct \textit{modes of credentialing} to defend their authority. Software engineers emphasized technical credentialing, relocating expertise to verifying and owning AI-assisted work; UX designers emphasized interpretive credentialing, staking claims on problem framing and evaluative judgment; journalists emphasized moral credentialing, grounding claims in public accountability. These are emphases rather than exclusive types. Members tied accountability to the contribution they claimed: who can audit (engineers), justify (designers), or publicly defend (journalists) the work. They saw these claims as provisional, holding only while audiences found the expertise legible. We theorize occupational credentialing as the evidentiary work through which members seek to sustain authority under technological disruption. We argue that an occupation's vulnerability to AI depends on how much its standing rests on artifacts AI can imitate, not only on which tasks AI can perform.

\else
\begin{quote}
\small Occupational authority rests on expertise and on the capacity to make it recognizable to the audiences that grant deference. For knowledge occupations, recognition has long depended partly on artifacts of skilled labor, which audiences read as evidence of competence. Generative AI (GenAI) makes plausible versions of such artifacts cheap to produce, shifting the burden of proof from the output to the process behind it. Drawing on 120 interviews from 2023 and 2025 with software engineers, UX designers, and journalists, we examine how occupational members respond when artifacts become less reliable signals of expertise. Participants in all three occupations described GenAI as reaching the same point: artifact production. Because artifacts had served as evidence differently in each occupation, members emphasized distinct \textit{modes of credentialing} to defend their authority. Software engineers emphasized technical credentialing, relocating expertise to verifying and owning AI-assisted work; UX designers emphasized interpretive credentialing, staking claims on problem framing and evaluative judgment; journalists emphasized moral credentialing, grounding claims in public accountability. These are emphases rather than exclusive types. Members tied accountability to the contribution they claimed: who can audit (engineers), justify (designers), or publicly defend (journalists) the work. They saw these claims as provisional, holding only while audiences found the expertise legible. We theorize occupational credentialing as the evidentiary work through which members seek to sustain authority under technological disruption. We argue that an occupation's vulnerability to AI depends on how much its standing rests on artifacts AI can imitate, not only on which tasks AI can perform.

\end{quote}
\fi

A client who cannot read code can still see whether a system runs. A reader who cannot check the reporting can still see that a story ran under a byline in a reputable outlet. In both cases, the audience judges expertise it cannot observe directly through evidence that stands in for it. Occupational authority has never rested on knowledge alone. It also depends on the capacity to make expertise recognizable, evaluable, and defensible to the audiences that confer legitimacy: clients, peers, employers, the legal system, and publics (Starr 1982, Abbott 1988, Freidson 2001). To make these judgments, audiences draw on several kinds of evidence. Credentials and affiliations vouch for the person (Starr 1982, Freidson 2001). Everyday work and interaction produce deference within particular relationships (Huising 2015). Work products carry part of the case, because an artifact can show something of the expertise that produced it (Bechky 2003a, Ewenstein and Whyte 2009). No single kind of evidence settles the question, and occupations differ in how much weight their products carry. We refer to this mix as the \textit{evidentiary infrastructure} of occupational authority: the credentials, review processes, institutional names, and work products through which audiences judge whether expertise stands behind work.

Research on technology, work, and occupations has documented what happens when machines enter expert work. Earlier studies asked how new machines redistribute tasks and restructure roles and status orders (Barley 1986, Nelson and Irwin 2014). Studies of algorithmic systems asked how they impose new forms of workplace control (Kellogg et al. 2020), subject workers to evaluations they can neither fully see nor contest (Curchod et al. 2020, Rahman 2021), reorganize whose knowledge counts (Faraj et al. 2018, Pachidi et al. 2021), and complicate the judgments professionals make when machine outputs rival their own (Anthony 2021, Lebovitz et al. 2022, Anthony et al. 2023). The newest studies of generative AI (GenAI) extend the same logic. Field experiments measure how much task performance the technology adds or subtracts (Noy and Zhang 2023, Dell'Acqua et al. 2026), exposure indices rank occupations by how many of their tasks models can perform (Eloundou et al. 2024), and qualitative studies trace how GenAI reorganizes the process of expert work (Hsu and Bechky 2024, Retkowsky et al. 2026).

GenAI changes one element of the evidentiary infrastructure: the work product. It produces, on demand and at low cost, outputs that can look like expert work: fluent code, polished interfaces, publishable prose, and images that are hard to distinguish from the products of human creativity (Amabile 2020, Retkowsky et al. 2026). We do not claim that GenAI is the first technology to make plausible work easier to produce. What is distinctive is how cheaply, and in how many occupations at once, such work can now be produced (Bick et al. 2026). When a plausible output is cheap, it no longer ends an evaluator's inquiry on its own. Evaluators have more reason to ask how the work was produced, and members have more reason to show them. Our argument, in short, is not that GenAI makes human expertise less necessary but that it makes plausible work cheaper, which shifts the burden of proof from the output to the process behind it. What participants described as weakened was not human expertise. It was the output's capacity to answer, on its own, the questions audiences had used it to answer: who is competent, who deserves discretion, and who must answer when the work fails.

Several streams of research bear on what follows. Theories of jurisdiction explain how occupations lose ground to rivals that capture their problems (Abbott 1988). They say less about how an occupation can keep its tasks yet see the evidence linking those tasks to its expertise weaken. Huising (2015) shows that formal authority does not translate into deference on its own; professionals produce relational authority through everyday work that lets clients see and value what they know. The newest studies show AI entering the recognition process directly. Clients equipped with AI simulations can mistake detailed representations for reality, acquiring what Leonardi and Leavell (2026) call artificial certainty, an inflated confidence that erodes deference to experts. Professionals facing such clients must work harder in each encounter to enact their authority (Mayer et al. 2026). These studies examine deference within particular encounters. Interactional repair, however, presupposes a shared basis of evidence on which an expert's claim can rest, and cheap plausible output unsettles that basis. Yet we know less about what members of established occupations do when this happens to many occupations at once, and why their responses differ. We also know little about when their evidence practices stay within single encounters and when they become shared standards. These questions matter beyond any single occupation. If authority depends on evidence that audiences can read, then how occupations rebuild that evidence will shape who is trusted with consequential work and who answers when AI-assisted work fails.

Accountability poses the same problem from the other side. Authority concerns what occupational groups are recognized for; accountability concerns what they are answerable for, and to whom (Roberts 1991, Messner 2009). Both had run partly through the same artifact, because the deliverable that signaled competence also identified who stood behind the work. A technology that loosens the link between output and expertise can unsettle both at once. Research on technology at work has shown that responsibility can diffuse across sociotechnical assemblages or settle on those least able to contest it (Elish 2019, Curchod et al. 2020). Scholars have less often asked how accountability shifts when occupations rebuild the basis of their authority. We therefore study the two together.

The spread of GenAI across occupations offers a strategic research setting for this inquiry. Beginning in 2023, GenAI reached the core productive activities of many knowledge occupations within a short span. It diffused across the workforce faster than the personal computer or the internet before it (Bick et al. 2026), and it reached multiple occupational groups at the same point in the same period. This simultaneity lets us treat the disruption as roughly common across occupations and ask what varies in the response. We therefore ask two questions. First, \textit{when GenAI augments the tasks through which expertise has been demonstrated, what kinds of authority claims do occupational members construct in response}? Second, \textit{how and why do these claims vary in form across occupations, and under what conditions do members expect them to hold?}

We address these questions through a comparative, two-wave interview study of three knowledge occupations: software engineers, UX designers, and journalists. We selected them because each had evaluated competence differently before GenAI. Engineers were judged largely by whether their code ran and shipped, designers by whether they could persuade stakeholders of the judgment behind a design, and journalists through editorial review backed by the newsroom's name. This design holds the disruption roughly constant while varying how competence had been evaluated. It lets us examine how occupational arrangements, rather than the properties of the tool alone, shape how members see their authority as unsettled and how they defend it. We draw on 120 semi-structured interviews conducted in two waves. The first, in 2023, came when occupational groups first encountered GenAI in fragmented, ad hoc ways. The second, in 2025, came after two years of use had consolidated into recognizable workflows and emergent norms.

Participants in all three occupations, we find, described GenAI as reaching the same point: the production of the artifacts through which competence had been made legible. But artifacts had served as evidence of expertise differently in each occupation, so the break was felt in different places. Members of each occupation emphasized a different form of credentialing to defend their claims to expertise and authority.

Specifically, we find that software engineers claimed authority mainly through technical credentialing: as code became easy to generate, they located expertise less in writing code than in verifying, orchestrating, and owning AI-assisted production. UX designers claimed authority mainly through interpretive credentialing: as design artifacts grew cheap to produce, they placed their expertise upstream, in problem framing, taste, and evaluative judgment. Journalists claimed authority mainly through moral credentialing: they grounded their claims less in writing alone than in disclosure, provenance, and the public accountability on which journalistic trust depends. These modes were emphases rather than exclusive types. Members of all three occupations inspected work, argued for their judgment, and disclosed how the work was made; each occupation emphasized the kind of evidence its most consequential evaluators could check.

Members' accounts of accountability followed the same pattern. In none of the three occupations did members describe GenAI as loosening responsibility. In each, they described responsibility as intensifying and relocating to the credential the artifact could no longer supply on its own. Each occupation organized it around a different guiding question: who can audit the output (engineers), who can justify the judgment behind it (designers), and who can defend it publicly (journalists). In each occupation, members saw the settlement as provisional and uneven. They described the burden of sustaining it as falling hardest on juniors and cautious adopters, which narrowed the path by which the next generation had been expected to earn the same standing.

These findings advance research on technology and work in organizational theory in three ways. First, we examine what happens to occupational authority when plausible outputs become cheap to produce, a question that complements research on whether technology displaces or augments experts. Beyond displacement and augmentation, we argue, a further stake is the legibility of expertise: whether audiences can still tell from the work who is competent and who should answer for it. In our participants' accounts, the problem was not that GenAI outperformed them but that it cheaply produced work that was hard to tell apart from theirs. The artifact therefore revealed less reliably who was competent. We name the evidentiary infrastructure of occupational authority and show how occupational members seek to rebuild evidence of their expertise. Scholars have theorized the epistemic standing of what AI produces (Sergeeva et al. 2026); we add an account of what AI unsettles, the evidentiary standing of what experts produce. We therefore propose that occupational vulnerability to AI has two dimensions. The first is task overlap: how many of an occupation's tasks the technology can perform (Eloundou et al. 2024). The second is evidentiary dependence: how much of the occupation's standing rides on artifacts the technology can imitate.

Second, we develop a comparative typology of the modes through which occupational members re-articulate authority under such disruption: \textit{technical, interpretive, and moral credentialing.} We define the modes on the same three dimensions: what the claimed expertise concerns, how it is evaluated, and who controls the evaluation. Members of all three occupations used all three kinds of evidence. The occupations differed in which kind their most consequential evaluators could check, and that difference, rather than technical sophistication or proximity to the tool, helps explain which mode each emphasized. The typology also identifies when evidence practices harden into shared standards, as with engineering review gates and newsroom disclosure rules, and when they stay bound to single encounters, as for designers. This finding extends recent encounter-level studies of expert authority under AI (Leonardi and Leavell 2026, Mayer et al. 2026).

Third, we show why occupational credentialing claims may remain uneven and provisional, rather than necessarily producing a stable restoration of authority. Members saw each claim as holding only so long as its reconstructed expertise remained legible to, and accepted by, the audiences and infrastructures that evaluate occupational work: auditable systems for engineers, persuadable stakeholders for designers, and a watchful public for journalists. In proposing audience legibility as a condition of durable authority, we connect the sociology of occupations (Abbott 1988) to work on accountability (Roberts 1991, Karunakaran 2024). Where accountability comes to rest follows from where authority relocates. Whether members can discharge that accountability in ways others recognize as legitimate may shape how durable the reconfigured authority proves. Participants described the burden of producing such evidence as falling hardest on juniors, whose routine production had also been their apprenticeship. These settlements therefore raise the question of how occupations will reproduce the judgment their new credentials require.

\section{THEORETICAL BACKGROUND}

\subsection{Technological Change and Occupational Authority}

\paragraph{\textit{\textbf{Occupational Change under New Technologies.}}} Research on technology and occupations shows that technologies can redistribute tasks, alter roles, and change relations among occupational groups (Barley 1986, 1990, Nelson and Irwin 2014). These outcomes emerge as technologies interact with existing practices, organizational structures, and divisions of labor (Orlikowski 2000, Bailey et al. 2022).

Technologies can move knowledge across occupational boundaries and alter whose judgment enters consequential decisions (Bechky 2003b, Faraj et al. 2018). Algorithmic systems extend these dynamics, introducing new forms of control and reorganizing the knowledge through which work is judged (Kellogg et al. 2020, Rahman 2021, Pachidi et al. 2021). Occupational groups may respond by defending jurisdictions, revising mandates, or emphasizing contributions that remain distinctive (Nelsen and Barley 1997, Fayard et al. 2017, Vaast and Pinsonneault 2021, Nelson et al. 2023). Automation can also remove the tasks through which junior members learn while requiring experienced members to build new forms of practical expertise (Bailey and Barley 2011, Beane 2019, Beane and Anthony 2024).

One feature of this literature matters for our purposes: most studies follow a single occupation absorbing a particular technology. That design fits a scanner or a scheduling algorithm, which enters one occupational domain at a time. It fits less well a general-purpose technology that reaches many occupations at once and disturbs something other than the division of tasks. Occupations vary in the knowledge they claim, in how competence is evaluated, and in which audiences grant them discretion. Comparing occupations that face the same disruption can therefore reveal how occupational arrangements, rather than the tool itself, shape the response (Abbott 1988, Eisenhardt 1989). These three sources of variation correspond to the dimensions on which we later compare credentialing: what the claimed expertise concerns, how it is evaluated, and who controls the evaluation. Seeing what GenAI disturbs, though, requires stepping back from tasks to the foundations of occupational authority.

\paragraph{\textit{\textbf{From Occupational Work to Occupational Authority.}}} We define occupational authority as the socially recognized right of an occupational group to exercise discretion over consequential work (Starr 1982, Abbott 1988, Freidson 2001). Specialized knowledge is central to authority, but knowledge alone does not secure it. Employers, clients, peers, neighboring occupations, regulators, and publics must accept occupational expertise as a legitimate basis for deference (Collins and Evans 2007). Occupational authority is therefore relational, an ongoing accomplishment negotiated between occupational claims and the audiences that credit them (Eyal 2013, Huising 2015). Huising's (2015) comparison of two safety professions makes the point concrete. Both groups held the same formal mandate, yet only the group whose everyday work kept it inside clients' laboratories could convert that mandate into voluntary deference. Authority, on this view, is not conferred once but produced continuously through work that makes expertise visible to those who must defer to it. Part of this production runs through the work's products and the material practices around them, as studies of workplace artifacts (Bechky 2003a) and occupational mandates (Fayard et al. 2017) show.

The relational view contains an evaluation problem. Audiences usually cannot evaluate specialized knowledge directly, so they rely on qualifications, affiliations, and observable features of occupational work (Starr 1982, Freidson 2001). Formal credentials address the problem at the point of entry. Everyday deference, however, is renewed much closer to the work, and, in knowledge occupations, one consequential proxy is the work product itself. Workplace artifacts represent occupational jurisdiction and carry situated knowledge to people who never observed its production (Bechky 2003a, Ewenstein and Whyte 2009). Artifacts, therefore, operate both as outputs of occupational work and as evidence of the expertise involved in producing them.

The certification is inferential rather than intrinsic. An artifact vouches for its maker only under shared understandings about how such artifacts come to exist and what their production demands. Occupations also differ in how the inference runs. Some outputs can be tested in use: the system runs or it does not, although running is not the same as being sound. Others disclose only part of the expertise behind them, concealing the judgment that determined what was worth making. Still others borrow evidentiary force from an institution, a masthead or a firm, whose name warrants what the individual produced. These differences stay in the background as long as producing a plausible artifact requires training, because audiences seldom need to ask what, exactly, the artifact shows. They come to the foreground when plausible artifacts become cheap to produce.

\paragraph{\textit{\textbf{GenAI and the Reconfiguration of Occupational Authority.}}} GenAI brings these differences to the foreground by loosening the link between visible output and expertise. It can produce, at human-like quality, outputs that once required substantial occupational labor (Amabile 2020). It directly affects core tasks in professional writing, customer support, consulting, software development, and news production (Noy and Zhang 2023, Dell'Acqua et al. 2026, Cools and Diakopoulos 2026), and it has diffused faster than earlier general-purpose technologies (Bick et al. 2026). Yet gains vary with domain expertise (Krakowski et al. 2026, Tambe 2026), and junior members may struggle to recognize its risks (Kellogg et al. 2025). Similar-looking artifacts can therefore reflect different human and machine contributions, while users may remain uncertain about ownership of AI-assisted output (Draxler et al. 2024).

Qualitative studies are beginning to trace what these capabilities do to expert work. Retkowsky et al. (2026) show that GenAI collapses the stages of creative production into a single negotiation between a skilled worker and the model. Generated images look so complete that they anchor client expectations before human judgment has run its course. Hsu and Bechky (2024) find that GenAI unsettles the categories through which creative contributions are classified and valued. Lebovitz et al. (2022) show that radiologists who could not interrogate opaque AI outputs fell back on their own know-how to decide when to engage them. Expertise, these studies suggest, migrates to activities before and after visible production: defining the problem, evaluating an output, deciding whether a result fits its context (Anthony 2021, Anthony et al. 2023). A related line of work shows AI reshaping the encounter between experts and their audiences. AI-generated representations can read as more certain than the futures they depict. Experts who amplify that detail lose deference, whereas those who temper how outputs are presented preserve their authority (Leonardi and Leavell 2026). Professionals also work interactionally to enact authority over clients confronting AI outputs (Mayer et al. 2026).

These studies establish that GenAI changes how expert work is performed, organized, and received. They also converge on a broader lesson: what intelligent technologies unsettle is not only the division of tasks but the grounds on which knowledge claims are credited (Sergeeva et al. 2026). They leave open a related question: how do members keep their expertise recognizable once plausible outputs become cheap to produce? Interactional defenses of the kind Mayer et al. (2026) document presuppose some shared evidence on which the expert's claim can rest. And the problem runs deeper than presentation. Pakarinen and Huising (2025) argue that expertise is generated, applied, and recognized relationally, and they identify recognition as the moment that automation strains most, precisely because relational expertise resists extraction into inspectable outputs. Redefining occupational work is therefore not equivalent to reconfiguring occupational authority. A revised contribution supports authority only when relevant audiences recognize it as a credible basis for deference. Three questions remain open. How do occupational members try to rebuild that evidentiary link once technology weakens it? Why does the rebuilding take different forms in different occupations? And does it stay within particular encounters or become a shared standard? A comparative design helps answer them. If occupations facing a common technological capability reconfigure authority differently, the variation is unlikely to reflect the technology alone. It is more likely to reflect how each occupation's expertise had been demonstrated, which contributions remain consequential, and what its audiences can observe.

\paragraph{\textit{\textbf{Occupational Authority and Accountability.}}} Accountability refers to a relationship in which an actor must explain and justify conduct to an audience able to question the account, evaluate it, and impose consequences (Roberts 1991). It is analytically distinct from authority: authority concerns whose expertise warrants discretion and deference, whereas accountability concerns who must explain and defend the exercise and consequences of judgment (Sinclair 1995, Messner 2009). The two need not align, but occupational arrangements commonly connect them: groups granted discretion are expected to explain how they exercised it (Starr 1982, Freidson 2001). \textit{The same artifact that carried authority also carried accountability}: whoever demonstrably made the work stood behind it.

Technology complicates this relationship by distributing production and control across professionals, managers, system developers, vendors, datasets, and technical infrastructures. Responsibility can grow diffuse within such assemblages (Orlikowski and Scott 2014), condense on whichever human stands nearest the failure (Elish 2019), or be assigned to those least able to contest it (Curchod et al. 2020, Rahman 2021). Digitally mediated scrutiny can also intensify accountability while obscuring the arrangements that shaped the conduct under review (Karunakaran et al. 2022, Karunakaran 2024). Our primary concern is how occupations reconfigure authority. We treat accountability as an implication of that reconfiguration. When authority is rebuilt around a different human contribution, that contribution also becomes what members must account for, and whether they can defend it may affect whether audiences continue to recognize their authority. If accountability was discharged through the artifact, and the artifact no longer reveals who did what, then answerability, like authority, must be rebuilt on new evidence.

\subsection{Interpretive Lens: Credentialing Dynamics in Occupations in the Wake of Technological Change}

Credentialing research addresses how audiences evaluate capacities they cannot observe directly. Formal credentials such as degrees, licenses, and certifications regulate access to occupational work and allow audiences to infer that practitioners have completed required training or met established standards (Collins 1979, Abbott 1988, Freidson 2001). Occupational artifacts provide more work-specific evidence because they connect expertise claims to particular instances of production (Bechky 2003a). Research on moral credentials adds two ideas that the occupational authority and mandate literatures do not stress. First, evidence of prior conduct can license later conduct. People who have established their credentials as unprejudiced feel freer to express views that could otherwise be read as prejudiced (Monin and Miller 2001). By \textit{licensing}, we mean this effect of prior evidence on how later conduct is read, not occupational licensure. Second, people seek such credentials strategically when they expect their later conduct to be doubted (Merritt et al. 2012). Using AI can look like a lapse in expertise or integrity, and evidence assembled in advance, such as a disclosure or a review record, may change how an audience reads that use.

We introduce \textit{occupational credentialing} as the process through which occupational members turn a claimed contribution into evidence that a particular audience can evaluate. Credentialing is distinct from the contribution itself: an engineer can check generated code carefully without anyone seeing the checking. It is also distinct from recognition, which depends on how the audience responds. We therefore treat credentialing as one step in a sequence, which we use to organize our analysis rather than as a model to confirm. An established sign of competence becomes questionable; members advance a revised claim about what their expertise consists of; they assemble evidence for that claim; a particular audience evaluates the evidence; and that response changes, or fails to change, their authority and standing. Attempts can stall at any step, as when a claim goes without evidence or evidence fails to persuade. Our interviews speak most directly to the first three steps. We observe the last two only where participants were themselves evaluators, such as managers and editors, or reported how evaluators responded. Credentialing can vary in what the claimed expertise concerns, how it is evaluated, and who controls the evaluation. An occupation may emphasize inspection, verification, and traceability; problem framing, contextual interpretation, and evaluative judgment; or provenance, disclosure, and willingness to defend the work publicly. We treat these as possible modes of credentialing rather than predetermined, exhaustive, or mutually exclusive responses.

Credentialing also clarifies how accountability is tied to the reconfiguration of authority. The evidence offered to support an authority claim indicates not only why occupational members should receive deference but also what contribution they are prepared to answer for. And the lens implies a durability condition. Occupational members may articulate a revised basis for authority and develop practices that provide evidence of it. Yet the reconfiguration remains fragile wherever employers, clients, peers, regulators, or publics cannot observe, evaluate, or accept the claimed contribution (Christin 2020). Credentialing therefore provides a comparative lens for examining how occupational members seek to reconfigure authority, how accountability is tied to those efforts, and why the results may remain provisional.

\section{METHOD}

This study uses a comparative qualitative design: 120 interviews with members of three occupations, conducted in 2023 and 2025. Such a design is well suited to theorizing a process that unfolds, in different guises, across several contexts at once (Eisenhardt 1989). In our case, we examine how members of established occupations interpreted threats to their authority and articulated new grounds for claiming expertise and accountability as GenAI increasingly entered the production of occupational artifacts. Rather than treating each occupation as a case to be documented in full, we pool evidence from all three to theorize this shared underlying process. Our aim, accordingly, is not an exhaustive comparison of what software engineers, UX designers, and journalists do. It is an account of how each confronted the same disruption. A machine could now produce, or at least convincingly imitate, the artifacts of skilled labor, so those artifacts could no longer reliably signal the competence of the person who delivered them. Building theory across heterogeneous cases in this way moves the analysis beyond any single empirical setting and toward claims that may apply more widely.

Our comparison operates along two dimensions. First, we compare three occupational groups whose competence had been evaluated in importantly different ways. Second, we compare across time. We conducted a first wave of interviews in 2023, shortly after general-purpose GenAI tools became widely available and first entered these occupations' core production tasks. We conducted a second wave in 2025, after AI-assisted work had consolidated into recognizable workflows and a new generation of tools had moved from the margins of the work toward its center. This design gives us two temporal snapshots: early accounts of what GenAI unsettled, and later accounts of how members defended their authority once AI-assisted work had become routine. We designed each wave as a cross-sectional study, and the three-occupation comparison took shape after the second wave. Among software engineers, 10 participants were interviewed in both 2023 and 2025, as were 17 journalists; the two waves of UX designers include different participants (\textbf{Appendix Table A5}). We therefore treat the waves as two temporal snapshots and describe change within individuals only where we interviewed the same participant twice.

\subsection{Occupational Contexts: Software Engineers, UX Designers, and Journalists}

Software engineers in our study work in project-based software organizations, writing, reviewing, integrating, and debugging code to deliver systems that function under real conditions. Competence in this occupation has often been judged against a seemingly simple standard and demonstrated in part through the artifact itself. A system that ran was taken as evidence of the expertise behind it, although code that runs is not necessarily sound. By 2023, GenAI coding tools could draft functions, scaffold boilerplate, suggest fixes, and produce fluent, runnable-looking code, entering the occupation precisely at the point of artifact production. By 2025, agentic assistants sat in the middle of daily development, generating code, documentation, and reviews.

UX designers work at the intersection of technology, business, and end users, translating user research, product goals, and technical constraints into interaction designs that are usable, accessible, and meaningful. Their authority has rested on two sources at once: the demonstrated craft of producing interfaces and the interpretive judgment of knowing which interface is worth producing. That judgment rests on an understanding of user needs that never fully surfaces in the finished artifact. GenAI entered this occupation first at the visible end of the craft in 2023, generating images, layouts, and copy. By 2025, it had arrived through vibe-coding tools such as Cursor, Lovable, Bolt, Replit, and Figma Make, which translate natural-language intent directly into working prototypes and code. These tools collapsed the traditional separation between designing and building.

Journalists produce verified stories for public audiences. Their authority is ultimately a claim on public trust. A story passes through source checking, angle selection, factual confirmation, and editorial scrutiny before it runs, and the byline binds both the individual journalist and the news organization to answer for it. GenAI entered the newsroom through its core writing labor, often informally and outside formal editorial systems, raising the question of what the byline still guaranteed and to whom.

\subsection{Rationale for Comparing the Three Occupations}

The value of comparing these particular occupations lies in the combination of what they share and where they part ways (\textbf{Appendix Table A1}). The occupations are similar in three respects. All are forms of knowledge work in which the artifact of skilled labor served, before GenAI, as an important site through which competence was made legible to others. In all three, GenAI directly automated core artifact production rather than peripheral tasks, so that the technological disturbance struck each occupational group at the same joint. And in all three, the quality of the output carries consequences beyond the occupation's own desk, making the question of who answers for AI-assisted work unavoidable rather than academic.

Against these similarities, the three occupations differ systematically in ways we use for theory building. They differ in how competence had been evaluated before GenAI: through testing whether systems ran and shipped (engineers), persuading stakeholders of the judgment behind a design (designers), or editorial checks backed by the newsroom's institutional credibility (journalists). They differ in the audiences to whom members must answer: technical peers and clients who can inspect the work (engineers); cross-functional stakeholders who must be persuaded of the judgment behind it (designers); and an anonymous public that judges not only the work but the manner of its making (journalists). And they differ in organizational embedding, from engineers employed in engineering organizations, to designers positioned between engineering, product, and business functions, to journalists whose individual standing is inseparable from the institutional credibility of a newsroom. All three occupations absorbed the same technological shock while differing in how competence had been evaluated and in the audiences their members answered to. Patterns that recur across them are therefore unlikely to be idiosyncrasies of any single setting, which strengthens the generality of the theory we develop. We selected the occupations on these differences, so part of the variation we report is built into the design. Our analytical aim is therefore not to show that the occupations differ but to explain what members did with these arrangements under GenAI, and when they departed from them.

\subsection{Data Collection}

In total, we conducted 120 semi-structured, in-depth interviews across the three occupations and the two periods: 61 interviews in 2023 and 59 in 2025. We conducted all interviews with informed consent, audio-recorded and transcribed them, and removed identifying details from the transcripts. Each participant is identified by a code that combines occupation (SE for software engineers, UX for UX designers, and J for journalists), interview wave (23 for 2023 and 25 for 2025), and a participant number. For example, UX25-09 denotes a UX designer interviewed in 2025. Participants interviewed in both waves carry the same number in each wave, so SE23-01 and SE25-01 are the same person (SE23-01 to SE23-10 and SE25-01 to SE25-10; J23-01 to J23-17 and J25-01 to J25-17). In the findings, we cite participants by these codes and describe their role or experience only where it bears on the quoted account (\textbf{Appendix Table A4}).

\paragraph{\textit{\textbf{Software engineers.}}} We interviewed 15 software engineers in February and March 2023 (SE23-01 to SE23-15) and 10 in February and March 2025 (SE25-01 to SE25-10), all of whom had taken part in 2023. Participants were recruited through occupational networks in project-based software organizations, with purposive selection to cover both hands-on engineering roles and roles responsible for delivery and client outcomes. Participants spanned roles including backend and full-stack engineers, technical architects, solutions architects, enterprise consultants, and product managers working closely with engineering teams. Their experience ranged from early career to more than two decades, and their organizational contexts ranged from startups to large enterprises and consulting environments. The 2023 interviews covered everyday engineering work, occupational self-understanding, and early experiences with GenAI coding tools. The 2025 interviews covered how AI-assisted development had been woven into daily workflows, the review and disclosure practices forming around generated code, and where responsibility settled when such code failed.

\paragraph{\textit{\textbf{UX designers.}}} We interviewed 20 UX designers between April and July 2023 (UX23-01 to UX23-20) and 22 between April and June 2025 (UX25-01 to UX25-22). The 2023 participants were recruited through design-occupational communities and LinkedIn, supplemented by snowball referrals, with purposive selection for variation in seniority and organizational size. Participants worked in Europe, the United States, and Asia, in organizational contexts ranging from small startups to Big Tech enterprises with more than 10,000 employees. They varied in seniority from fewer than three years of experience to more than five. We recruited the 2025 participants through a screening questionnaire distributed across online communities frequented by designers. From 50 responses, we selected participants to ensure hands-on experience with at least one AI coding agent (e.g., Cursor, Replit, Lovable, Bolt, Figma Make) and diversity across roles, organizational sizes, and regions. Because this screen differs from the 2023 recruitment, some of the difference in workflows between the two waves of designers may reflect the sample as well as the technology. The 2023 interviews covered designers' workflows, their self-understanding as user advocates, and their early, largely assistive uses of GenAI. The 2025 interviews covered AI-assisted prototyping workflows, collaboration within teams, and the tools' implications for the design occupation.

\paragraph{\textit{\textbf{Journalists.}}} We interviewed 26 journalists between April and July 2023 (J23-01 to J23-26) and 27 between April and July 2025 (J25-01 to J25-27), 17 of whom had taken part in 2023. Participants were recruited through occupational contacts in newsrooms and journalism networks, followed by snowball referrals, with purposive selection across newsroom roles and outlet types. Participants spanned frontline reporters, editors, and senior newsroom managers, with occupational experience ranging from under two years to more than two decades, and covered a range of beats including social affairs and investigative reporting. The 2023 interviews covered journalists' understanding of their public responsibilities, their early and often informal experiments with GenAI, and their concerns about accuracy and credibility. The 2025 interviews covered the verification and boundary-setting practices that had formed around AI-assisted news production, newsroom AI policies and disclosure mechanisms, and how accountability was distributed across reporters, editors, and senior managers when failures threatened public trust.

\subsection{Data Analysis}

We analyzed the data iteratively in three broad stages, moving back and forth between repeated rounds of transcript coding and engagement with relevant literature, in the abductive manner described by Timmermans and Tavory (2012). In the first stage, we analyzed each occupation and each period separately, keeping the 2023 and 2025 corpora distinct to preserve the technological and occupational contexts in which participants articulated their experiences and interpretations. Open coding within each corpus produced codes such as ``artifact as proof of competence,'' ``fluent but wrong output,'' ``hidden verification labor,'' ``personal boundary-setting,'' ``relocation to supervision,'' and ``contested authorship.'' We also coded for intra-group variation by seniority, organizational context, and stance toward adoption.

In the second stage, we set these within-case findings against one another, comparing across occupations and across the two periods to trace what the cases shared and where they diverged. The comparison surfaced a common contrast between the two snapshots: 2023 accounts centered on doubt about what the artifact still proved, and 2025 accounts centered on the evidence members assembled to show that human expertise stood behind AI-assisted work. It also revealed that both the destabilization and the re-defense took systematically different forms across the three occupations, tracking the differences in evaluation and audience described above.

In the third stage, we interpreted these patterns through scholarship on occupational expertise and jurisdiction (e.g., Abbott 1988) and on how occupations absorb new technologies (e.g., Nelson and Irwin 2014, Anthony et al. 2023). Reading the data against this literature clarified part of the movement. In members' accounts, GenAI had not stripped these occupations of authority so much as displaced it. Members located authority in whatever the consolidated workflow still required a person to do, and accountability followed the same movement. Yet this literature left one pattern in our data unaccounted for. Across all three occupations, participants' accounts of the 2025 re-defense were saturated with the language of evidence rather than the language of tasks. Second-order themes such as ``disclosing AI use,'' ``demonstrating that the work was checked,'' ``justifying the design rationale,'' and ``vouching for the work in public'' all described members producing proof, addressed to a particular evaluator, that human expertise stood behind an AI-assisted output. Scholarship on occupational adaptation could explain that these occupations were redefining what they did; it offered less purchase on why each was assembling a different kind of proof for a different audience. Searching for scholarship that addresses how audiences evaluate capacities they cannot observe directly, we turned to credentialing research (Monin and Miller 2001, Merritt et al. 2012), importing it as a theoretically distant interpretive lens.

This analytical shift led us to reinterpret the comparison. The three guiding questions that had surfaced across the cases (who can audit, who can justify, and who can defend publicly) marked three distinct modes of credentialing. Through these modes, members of each occupation sought to re-establish a defensible domain of human expertise under AI. We label them technical, interpretive, and moral credentialing. We then returned to the transcripts and recoded the 2025 corpora for the evidence members offered, the audience that evidence addressed, and the accountability members associated with it. Finally, we compared these codes with the differences in pre-GenAI evaluation and audience described above. These steps yielded our comparative framework, which is organized around three themes: the basis of occupational authority, the locus of accountability, and continued authority and accountability challenges. The framework is summarized in \textbf{Appendix Table A2} and structures the findings below (\textbf{Appendix Table A3}).

\section{FINDINGS}

\subsection{Basis of Occupational Authority}

\paragraph{\textit{\textbf{Pre-GenAI: Traditional occupational authority.}}} Before GenAI, in participants' accounts, all three occupational groups grounded their standing partly in what evaluators could see of their work, though to different degrees. For software engineers, competence came down to a deceptively simple test: did it work, and did it ship? As one engineer described, you had to know ``from day one what the end deliverable is'' and then ``figure out and quickly adapt to learning and then applying it in the best possible way.'' The code also ``has to be in a pretty standard format'' (SE23-14). This standard became clearest when work failed. A technical architect recalled a sprint in which one engineer had produced nothing usable. From the outside, nothing appeared wrong until the architect inspected the work itself: ``He was just full of nonsense; there was nothing. And it wasn't until I just saw what he had, that determination could really be made'' (SE23-02). A manager described a new engineer who ``oversold his skill sets'' and who, once placed with the client, ``actually didn't have the skill sets to be able to just jump in and start coding everything'' (SE23-08). In these accounts, evaluators learned who was competent by looking at what the person produced.

For UX designers, competence was harder to isolate. Craft remained inseparable from interpreting users' needs, and a finished interface could not reveal whether a designer truly understood those needs or had simply produced something appealing. Much of designers' work therefore involved defending that interpretation. As one designer explained, ``I spent 50\% of my time convincing others, arguing for buy-in, and a lot of operational tasks. Communication not directly related to design is the main challenge'' (UX23-08). Another described ``having to convince others that UX is necessary'' because ``some organizations think they can do it themselves'' (UX23-12). Designers' authority therefore extended beyond the visible output to deciding what was worth building and persuading others of it. As a third designer noted, ``at the early stage, truly understanding our users, finding the right pain points; it is challenging to understand users and know it is the right thing to build'' (UX23-10). In these accounts, a designer's authority rested on both the craft of producing the interface and the empathetic judgment of knowing which interface to produce.

For journalists, authority rested on the news article and the publicly recognized credibility of the editorial judgment behind it. Before publication, stories passed through source checking, angle selection, factual confirmation, and editorial scrutiny, with the bylined journalist accountable for the result. As one senior editor explained, ``A journalist has to verify information while gathering material and make judgments about what is fair and responsible. That is really the core of journalism: being accountable to the public'' (J23-03). Yet the byline was not only personal: a senior manager and editor said it represented both the writer's ``willingness to bear risk and take responsibility for the article'' and the newsroom's ``social credibility'' (J23-08). Journalistic authority, in short, combined individual editorial judgment with the institutional credibility that publicly backed it.

Set side by side, these accounts show that in all three occupations the work product was one source of evidence among several, and that its weight differed. Engineers' evaluators judged competence partly by inspecting what an engineer had produced; designers spent much of their time persuading others of judgment that the interface did not show; and journalists' stories drew credibility from editorial review and the newsroom's name as well as from the reporting itself. These differences shaped how members of each occupation experienced the disruption once plausible versions of the same artifacts became cheap to produce.

\paragraph{\textit{\textbf{2023: Destabilized authority under GenAI shock.}}} When GenAI arrived, members of each occupation described it as disrupting the point where artifacts had signaled expertise. Machines could now produce work that looked expert, so the artifact revealed less reliably whose competence stood behind it. What members described as disrupted depended on what the artifact had served as evidence of in each occupation.

For engineers, GenAI went directly after code. By 2023, it could draft functions, scaffold boilerplate, suggest fixes, and produce fluent, runnable-looking code, taking over the production that ``did it work, did it ship'' had long measured. In early 2023, the engineers we interviewed had only begun to try these tools, and their first reaction concerned fluency. A software architect who had tried ChatGPT described ``a lot of confident, but wrong answers'' (SE23-12). Engineers interviewed in 2025 looked back on this early worry as the start of a lasting split over how far to rely on the tools. One recalled that AI had quickly become ``a starting point,'' such that ``if I didn't have AI, I'll be searching on the Internet'' (SE25-07). Whatever their reliance, engineers shared the concern first voiced in 2023: the same fluency that made AI useful made it dangerous, because wrong code no longer looked wrong.

The ability to catch errors depended on what engineers already knew. Interviewed in 2025, one technical architect said that ``you have to filter everything that you get out of this model today through lines of expertise'' (SE25-02). Yet even deep expertise was not foolproof. Looking back in 2025, a consultant with nearly 24 years of Java experience recalled overlooking a subtle flaw in AI-generated authentication code (SE25-05):

\begin{quote}
``It just generated a few lines of really bad code to cause like major bugs. This was not like learning new code or anything. It was on Java. I've been in Java for almost 24 years now and it was a very complex authentication thing and protocol issue. It was like one packet, a few bits off on something, and at a glance I just noticed that I just glossed over and thought, hey, this looked okay. But it wasn't until there was an accounting issue.''
\end{quote}

This episode is, first, a quality problem: a veteran engineer missed a flaw at a glance, and it surfaced only later as an accounting issue. Its bearing on authority is narrower. It shows why engineers came to treat checking, rather than code, as the part of their work that had to be shown. If a veteran could miss the flaw, a manager or client looking at the same running code could not tell from the code alone whether anyone had checked it.

For designers, GenAI first entered the visible end of craft in 2023, generating images, layouts, and copy, the hand work that had once served as evidence of skill. Senior designers worried that visible execution was becoming the easy part, while the judgment on which their professional standing rested remained difficult for outsiders to see. They therefore resisted equating polished surfaces with good design. As one designer argued, ``getting to know core value is more important. It should not be just judged by beauty'' (UX23-01). The same designer contrasted ``generic things'' with the ``specific things'' grounded in understanding particular users. Designers were defending the basis of their professional standing: originality, taste, and the judgment that made a design a considered response to a problem. A veteran worried that companies might hand junior design work to ``prompters'' who ``don't necessarily have the correct training or perspective to do the work right'' (UX23-16). Another anticipated the same doubt from colleagues: ``Developers may think we don't need UX designers anymore, we can do the design'' (UX23-12).

The same tool meant different things depending on where a designer stood. One new graduate estimated that GenAI could affect ``40-50\%'' of entry-level work like hers, while ``more senior people will be more independent'' (UX23-03). Another junior designer saw automation as a way to ``shorten my gap from other senior designers'' (UX23-13). For a veteran of more than a decade, the concern was losing the most valued part of the work (UX23-08):

\begin{quote}
``I very much enjoy the UI and UX design part, I want to do it myself, and don't want AI to do it. I hire an assistant to do administrative tasks, but not to do designs. I want AI to be my apprentice. Humans do the creative and complex parts, and apprentices fill the colors or draw the lines\ldots{} The work that humans enjoy to do should not be replaced by AI.''
\end{quote}

This designer wanted AI kept in its place: an apprentice filling in the lines, never the hand drawing them. The wish marks where designers located their claim. The execution could be handed off, while deciding what was worth making and whether the result actually served anyone stayed with a person.

For journalists, GenAI began to enter the newsroom's core writing labor in 2023, drafting copy, summarizing transcripts, synthesizing background, and generating headlines, routines that had long distinguished trained journalists from others. The workflow shifted faster than journalists could steer it, and they had little role in building the technology. A senior editor of more than 15 years found it ``disturbing'' that GenAI could produce something that looked like journalism while bypassing the professional judgment behind it (J23-01):

\begin{quote}
``The GenAI machine can generate something that looks like journalism. That's what's disturbing. Which angle to take on a story, which sources to pursue, each of these used to have its own course in journalism school, and then its own layer of professional training once you arrived in a newsroom. Now I see junior journalists handing some processes over to AI. That is obviously wrong. Every step of news production requires serious professional judgment... Only then can we live up to our responsibility to the audience.''
\end{quote}

What unsettled journalists was precisely this appearance of journalism without the training and judgment it once implied. The opacity of the technology deepened the concern: ``almost no journalists know how GenAI actually works. It is like a wizard that has suddenly appeared'' (J23-02). So did its unreliability. A newcomer called it ``both stupid and smart'': at its best, it could ``almost replace me, generating fluent drafts that I only need to revise,'' but at its worst it was ``full of holes.'' His greatest concern was that ``we do not want to trigger a crisis of public credibility'' (J23-22). A fluent draft could carry fabricated facts or misattributed quotes under a real byline, undermining the accuracy and attribution that a journalist's name was supposed to guarantee.

Some journalists pointed to a boundary that AI could not cross: ``As long as AI cannot physically be present at a news event, it will never be able to replace a journalist'' (J23-09). Physical presence, however, could not answer a doubt that journalists saw emerging among readers, who were asking whether stories had actually been written and verified by the people whose names appeared on them. As one editor described the anxiety, ``Since the rise of AI, many news organizations have experienced incidents like this. We are all anxious that we might be next. The damage to public trust could be immeasurable'' (J23-05).

What the three occupations shared was the disruption; what differed was where it landed. In each, members described GenAI as automating core work and weakening the artifact as evidence of expertise, but the destabilization they described reflected what that artifact had previously supported. For engineers, the problem remained internal and centered on audit: execution no longer demonstrated competence, and authority rested on distinguishing sound output from fluent nonsense. For designers, automation weakened execution as a basis of authority while leaving evaluation human, creating divisions around seniority. For journalists, the disruption turned outward because their authority depended on public trust, making emerging audience doubt the central threat.

\paragraph{\textit{\textbf{2025: Emerging credentialing claims and practices.}}} By 2025, the question was no longer whether GenAI belonged in the work but how the work had reorganized itself around it. The fragmented, often private experimentation of 2023 had hardened into recognizable workflows. In describing these emerging workflows, occupational members increasingly articulated new grounds for defending their expertise rather than simply returning to earlier understandings of professional work. As participants questioned the artifact's capacity to certify expertise, they located their authority claims in forms of human contribution that remained important within AI-assisted workflows. These forms of contribution (governing, framing and judging, and vouching) became the foundations of technical, interpretive, and moral credentialing, respectively. In none of the three did members describe a clean restoration. They described a provisional re-defense, resting on practices that required continuous upkeep.

For engineers, AI became increasingly embedded in daily production from 2023 to 2025, supporting code writing, documentation, pull request review, and translation across languages. A technical architect called it ``kind of a much more regular component in my workflow'' (SE25-02), while a veteran consultant described adoption as moving from gradual growth to ``hockey stick effects'' (SE25-05). Yet consolidation varied sharply across organizations. At one conservative client with a stringent approval process, people were ``even nervous about me using AI meeting tools to help generate notes'' because some did not want the details of their meetings exposed (SE25-04). At another legacy-minded employer, an engineer said the lawyers were ``very risk averse'' and did not want the company's IP shared (SE25-07). Elsewhere, adoption was far more aggressive. A senior backend engineer said that a feature that once took ``maybe one day to roll out'' now took about four hours with AI, and that management's expectations had risen with the speed (SE25-09). Levels of integration therefore varied widely, alongside one shared development: increasingly formal review gates around AI-generated code.

The review gates were where the change in the work showed most clearly. A solutions architect described the new coordination burden in distributed teams (SE25-10):

\begin{quote}
``It's no longer like, `Hey, I changed this, this and this,' and they say, `Go look at those as a code review.' There's especially with offshore partners\ldots{} 12 hours of development with AI tools is a very large scope of changes. So that kind of communication of what was changed can be radical\ldots{} it's almost like they need to use AI to understand what was changed. So ensuring, like the readme documents, make sure that those get updated.''
\end{quote}

Code review had become a documentation problem of a different order, rewarding whoever could orchestrate the pipeline and burdening whoever had to review its output. Inside these workflows, engineers no longer treated writing code as the evidence of their competence. A senior backend engineer described the change in his own hands: ``So previously I needed to write everything line by line. But now I just need to accept, scroll up, scroll down. So I'm kind of like a scroll up, scroll down'' (SE25-09). Production had become closer to review, and several engineers located their standing in what surrounded the output. The same solutions architect described his new advantage. Product people ``don't buy in until there's something visual that they can see,'' so he used AI to build proofs of concept that ``actually turn into MVP applications.'' He could do so because ``I know exactly what components I want to have built, I know where they need to run,'' and ``I can have AI do a, you know, 80 to 95\% completion job on all of it'' (SE25-10).

The model did the bulk of the building; the architect's claim to authority lay in knowing what to build, where it had to run, and how to hold it together. Others placed the claim in checking the output. One engineer said that whatever the tool produces, ``it's up to you, the person,'' to review, test, and debug it (SE25-07). A senior backend engineer said that for someone who does not know design principles, ``the AI is gonna give you code that will smell'' (SE25-09). AI fluency itself had become table stakes: ``anybody that's working full-time in a software development environment understands the absolute necessity for using AI if you want to keep up'' (SE25-02). Engineers, in short, defended their authority through what we call technical credentialing. They claimed standing for supervising, verifying, debugging, and owning what generated code became downstream, and they treated responsible AI use as a marker of professionalism. They described this claim as conditional: if AI-assisted output could no longer be meaningfully audited, the supervisory claim would have nothing to rest on.

For designers, the scattered uses of 2023, such as copywriting, image inspiration, and the occasional layout, had by 2025 consolidated into something that reorganized the shape of the work itself. All of the designers we interviewed in 2025 used AI coding agents. The two-stage rhythm of designing in Figma and handing off to engineering collapsed into a single iterative loop. Designers now translated intent into working prototypes and code through conversational prompting in tools such as Bolt, Lovable, Replit, Cursor, and Figma Make. A senior design specialist called the shift ``liberating'' (UX25-19). A design manager at a large technology company with more than 15 years of experience described the change (UX25-09):

\begin{quote}
``Before, I tend to procrastinate, but now I can start playing around more easily. It is like a snowball. You start with something quickly, and more ideas come up. From ideas in my head to ideas I can see. Skip Figma. Iteration you can do, Figma is slow. Easy to get feedback, not using messy Figma. Also fun.''
\end{quote}

Here, too, consolidation was uneven, splitting along organizational context and individual fluency. At startups, designers reached for the tools with little hesitation; at large enterprises, the picture inverted. A designer at a large software company said that at big companies ``data is a big concern, don't run data into ChatGPT, run their own model'' (UX25-05). Another explained, ``There is compliance issue, so cannot upload existing designs to these AI tools\ldots{} in-house, confidentiality is required'' (UX25-04). A third, working on enterprise products, found that the tools failed about 20 times in 100, which left their outputs ``a toy'' that could not ``enter into engineering'' (UX25-06).

Across these settings, designers developed a hybrid practice combining rapid generation with structured critique. Their work shifted from executing interfaces by hand toward framing prompts, steering outputs, and articulating design intent. As prototypes became easy to generate, designers claimed that their expertise now lay upstream of the artifact, in setting intentions, framing problems, and judging whether an output was good. We call this claim interpretive credentialing. A designer at a large software company, describing a hackathon project, stated it directly (UX25-05):

\begin{quote}
``I opened Lovable, put in ideas, prompted. Even before I could drag a component in Figma, Lovable had already gotten me 60\%. The moment I saw that, I thought: I will lose my job if I focus on the pixel design. During iteration, you still need a designer to figure out what's working and what's not working, and give proper prompts to improve the initial version. We can still keep our job.''
\end{quote}

The claim was contested. A designer with a data science background who had founded a startup said of the early-stage company, ``We are not relying on designers,'' because the priority was to ``make sure functionalities can work'' (UX25-11). The only designer at another startup said it was now ``hard for design to be the design decision maker'' when engineers could design and implement on their own (UX25-01). In both settings, a working product counted for more than the judgment designers claimed to add.

Designers located their contribution in judgment: one said the designer increasingly builds ``standards, principles, judgement logics'' rather than merely applying them (UX25-06). Designers also described how hard this basis was to hold, because AI could generate polished prototypes faster than they could evaluate them. A designer of seven years described the resulting uncertainty: when bugs appeared, ``I cannot fix it, also cannot ask it to fix it,'' and the tool, ``still confident in tone,'' would report ``already fixed the problem'' when ``actually it's not fixed'' (UX25-10).

The finished-looking artifact no longer showed how much of the thinking had been the designer's. Authorship therefore became newly unsettled: who could claim the work as their own, and who had merely prompted it into existence? Designers recognized the weakness of their claim. It rested on a contribution that the artifact no longer showed and that others had to take on their word.

For journalists, GenAI entered quietly and privately between 2023 and 2025, summarizing transcripts, structuring outlines, drafting background paragraphs, generating headlines, and smoothing phrasing, often on personal devices outside formal editorial systems. By 2025, writing had become inseparable from checking. As one newcomer put it, ``We cannot simply take everything AI does at face value. It has to be checked manually. And even if it was done by a colleague, it still needs to be checked again'' (J25-21). In these accounts, GenAI redistributed rather than removed journalistic labor, reducing drafting while increasing verification, correction, and review. These practices remained largely informal. As one editor explained, ``Although the newsroom has not explicitly required us to do this, we now repeatedly check our own drafts, as well as the drafts and materials that colleagues pass on to us.... So we have to check everything again and again'' (J25-13). Yet repeated checking could not eliminate uncertainty about where the next reputational crisis might arise. One journalist explained that once a reputational crisis broke out, ``both the bylined journalist and the news organization can face serious trouble.'' The journalist added that it was ``becoming harder and harder to predict where a public crisis might come from'': sometimes from factual inaccuracy, but sometimes ``simply from readers feeling that your writing sounds hollow, empty, or lacking in substance,'' which ``are now read as signs of AI use'' (J25-18).

A senior editor described a widening but cautious pattern: more journalists using GenAI, almost everyone trying to decide where the line should fall, no one wanting their occupational life damaged by crossing it. As she put it, ``More and more journalists are realizing that AI can be useful and convenient in almost every aspect of our work. But the key question is how we regulate AI, and how we continue to uphold our responsibility to the public in the AI era'' (J25-06). Because most newsrooms had not said where the line was, many journalists urged them to establish detailed AI policies and disclosure mechanisms, for public transparency and for accountability among colleagues. A journalist of two years' standing described how that silence pushed the risk downhill (J25-12):

\begin{quote}
``If a newsroom were to issue a formal GenAI policy, then journalists could point to that policy when problems occurred. But if no detailed policy existed, any resulting problem could be treated as the individual journalist's responsibility. So newsrooms' attitudes toward whether to develop such policies are often ambiguous and conflicted. But without some kind of collective effort, I don't think journalists can really solve this problem on their own.''
\end{quote}

Senior editors also expected that the reputational bill for any failure would land on the institution's name, regardless of who had touched the keyboard. The private workaround was therefore hardening into a matter of collective coordination. Through these emerging norms of mutual checking, disclosure, and early provenance practice, journalists defended their standing through what we call moral credentialing, and they did so more collectively than engineers or designers. They did so under a pressure the newsroom could not contain, because journalistic authority is ultimately a claim on public trust. Journalists described a public that had grown alert to any sign of AI involvement and quick to penalize it. Journalists expected that a heavily verified, carefully edited article could still be read from the outside as simply ``AI-written,'' and they doubted that internal rigor could answer that suspicion. Participants reported that some news organizations had begun to expect journalists to disclose their use of AI proactively, and that some were developing their own internal AI platforms. As one newsroom manager explained, ``We are working with technology companies to build our own AI-assistant news production platform so that we can oversee how journalists use it while also preventing potential copyright issues'' (J25-02). Participants also described another emerging practice: the creation of dedicated ``AI news zones.'' In these designated sections, newsrooms explicitly informed readers that the content was AI-assisted, or even partly written by AI and subsequently reviewed by humans. Journalists acknowledged that ``readers tend to be more tolerant of AI use in these AI news zones than in traditional news coverage'' (J25-11).

In members' accounts, 2025 reads as the mirror image of 2023. The shock had weakened the artifact as evidence of expertise; members rebuilt their claims on what the artifact had never fully shown. Engineers located competence in governance: the supervision and downstream ownership working code never showed. Designers made the invisible half of their claim explicit and load-bearing: intention, framing, and evaluative judgment. Journalists leaned harder than ever on a collective credibility now negotiated in full public view. Each recovery bore the imprint of its 2023 exposure, and none reached equilibrium. The engineer's oversight holds only while output stays auditable, the designer's framing only while others grant that the unseen judgment was real, and the journalist's credibility only while a watchful public keeps extending it. In every case, members described authority as re-defended rather than restored, and the question follows: if the artifact no longer settles who is competent, who answers when something goes wrong?

\subsection{Locus of Accountability}

If the basis of authority concerns what occupations are recognized for, accountability concerns what they answer for. Here the three occupational groups diverged most sharply. Participants articulated different loci of accountability, emphasizing distinct responsibilities and the audiences before whom their contributions should be justified. In none of them did members describe GenAI as loosening responsibility; in each, they described it as intensifying, but as attaching to a different question. For engineers, the question was who could audit the output; for designers, who could justify the judgment behind it; for journalists, who could defend it publicly. The split went beyond these questions. Engineers answered through a technical credential: the demonstrable capacity to verify and own a system's behavior. Journalists answered through a moral one, staking responsibility on public trust. Designers sat between them: still answerable for the product by the old technical standards of usability and fit, but increasingly answerable, too, for the rationale and values behind work the artifact no longer proved was theirs. In members' accounts, each occupational group met the destabilization of 2023 not by surrendering accountability but by relocating it to the credential the artifact could no longer supply on its own. That credential was technical for the engineer, moral for the journalist, and interpretive for the designer, whose claims had to pass both technical and public tests.

For engineers, accountability stayed anchored where authority had always sat: in technical expertise. Even as AI made code easier to produce, engineers held that responsibility rested with whoever could verify, audit, and stand behind what a system actually did. In their view, liability did not dissolve when a model wrote part of the code; it followed the engineer who could inspect that code, validate it, and own what happened once it shipped. Two participants who evaluate engineers' work described the standard they apply. A manager said that when a deliverable has problems, ``I ask the person who created the deliverable how it came about, and was it checked?'' (SE25-06). A product manager who had chosen not to use AI himself framed the matter around the engineer's capacity to answer (SE25-08):

\begin{quote}
``If there was a software engineer who used AI to help generate part of the code in the application that we're building, I don't care if that programmer uses AI. I trust them\ldots{} And as long as they're also being transparent about it\ldots{} It would only be an issue if they didn't tell anyone they were doing it. And then there was a problem.''
\end{quote}

Accountability, in his account, turned on transparency and trust rather than authorship, on whether the responsible engineer could be relied upon to disclose what the tool had done and to stand behind the result. Engineers held that this responsibility could not be delegated to the tool, because the knowledge it rested on was not the kind a prompt could hold. A solutions architect was emphatic that this understanding lived in the person: ``it's not as easy as putting a system prompt in there to say you are a product owner or you are a project manager\ldots{}. You do things that only you know about the company, and you can't system prompt your way out of it'' (SE25-10).

For engineers, then, the locus of accountability was technical audit: the ability to inspect, validate, and assume liability for AI-assisted output, together with a growing demand for procedural visibility around how that output was made. A product designer working closely with engineering teams warned that without it the work would fragment beyond reckoning: ``there will be so many variations. It's like a factorial.'' The same engineer urged that everyone ``put some disclaimer: `Oh, I wrote this code, or I did this design with AI,' just so people know that it's not 100\% your own creation'' (SE25-01). Software accountability remained technical at its core, and it now ran through the question of who could audit, and prove they had.

For designers, accountability split in two and had to be held on both sides at once. One side never moved: the product itself still had to be answered for. AI could generate a screen, but whether that screen was usable, accessible, and actually right for the user remained the designer's responsibility. It was judged by the old standards, not waved through because a tool had produced it. Designers had stated this position as early as 2023. ``Decision making process should never be done by AI,'' one said then. ``We are the brains and AI are the hands. Important decisions are not going to be taken by AI'' (UX23-11). Another insisted in the same year that the substantive tests still applied no matter what had drafted the interface: ``UX design is not just about prettiness, it is also about usability, accessibility. With actual user testing, we need real human users to improve the designs, which cannot be done by AI'' (UX23-14).

But a second side opened that the artifact had once settled silently. With AI now doing the producing, execution had decoupled from the designer's hand, and the finished screen no longer showed how much of the thinking was the designer's. Accountability therefore extended past the product to the rationale behind it. The designer now had to be able to justify that the judgment, the values, and the reading of users were genuinely theirs. One designer working in Figma Make returned to the same uneasy word twice in the interview (UX25-21). Discussing ownership, the designer said, ``If I use it, I have to give credits to AI\ldots{} I feel like cheating, I save a lot of time, I am not creative anymore.'' Discussing creativity, the designer said, ``I feel like cheating, I don't feel I work hard to get the results.'' The unease named the new exposure: with the artifact no longer vouching for contribution, a designer's claim on the work had to be argued rather than shown. Some answered with disclosure, ``let people see it's AI generated\ldots{} Be transparent'' (UX25-05), while others held that authorship survives any tool: ``what you create is yours, the output is yours'' (UX25-13). And some found the question genuinely open, a senior specialist mourning the craftsmanship that had once made the answer obvious: ``Is it my idea? I may hear it from somewhere else, from AI, whose ideas are? I don't know the ownership'' (UX25-19). Designers stood accountable on two fronts at once: for the product, judged as it always had been, and for the rationale, which they now had to justify because the artifact no longer did it for them. Their claim had to meet the technical tests of usability and fit and also be believed by those who never saw the judgment behind it, and neither test could carry the weight alone. This is the hybrid position that interpretive credentialing names.

For journalists, the locus of accountability remained publication, and through publication the public. A flawed output was never just a technical lapse; it could become an editorial failure, a reputational failure, or a breach of public trust. The question in every newsroom account was who would answer for the text if it later came under scrutiny. The answer was unequivocal and collective. As one senior editor stated it: ``If AI participates in the production of news at any stage, the journalist and editor take full responsibility. No excuses. If something goes wrong, it is on us'' (J25-08).

AI did not dilute that responsibility; it loaded more checking labor onto it. Because much of that labor was invisible (the claims re-verified, the fabricated details stripped out, the sentences rewritten to meet newsroom standards), the burden of accountability fell on work no reader could see. The stakes of being seen to have used AI at all were existential. ``If readers see AI-written, that alone can damage trust,'' one frontline journalist warned (J25-15). A senior editor was blunter still: ``if readers discover that AI was used in writing, or in any other stage that was not properly scrutinized, and it leads to hallucinations or factual errors, then we are finished'' (J25-06). Here, accountability could not be settled by an internal audit or a defensible rationale. Journalists had to defend the work in public, before an audience that could neither see the verification labor nor be compelled to credit it. The journalist's credential was a capacity for public defense, to stand behind the work in the open, where the very fact of AI's involvement, disclosed or suspected, was itself on trial.

In short, the three loci of accountability track the same gradient that had run through the shock and the recovery. Engineers answered inward and downward, to the system and to the colleagues who would inherit it. Designers answered sideways, to clients and peers who had to be persuaded that the judgment behind a generated artifact was real and theirs. Journalists answered outward, to a public that judged not only the work but the manner of its making. In none of the three did members describe GenAI as relocating responsibility away from the occupational group. In their accounts, it pressed responsibility harder while making the expertise that discharged it less visible. What changed was the proof each had to offer: that they could audit, that they could justify, or that they could defend, and to whom.

\subsection{Continued Authority and Accountability Challenges}

The credentialing approaches articulated in 2025 remained contested and uncertain. Participants described persistent challenges to sustaining their claims and gaining recognition for them, and those challenges differed across occupations. For engineers, the open question was whether the oversight infrastructure that now carried their authority would stay credible. For designers, it was whether expertise that no longer showed in the artifact could keep being recognized at all. For journalists, it was whether internal control could ever settle a legitimacy that only the public could grant. Across all three, members described GenAI as having left occupational authority conditional rather than destroyed, resting on foundations that had to be actively maintained and that were unevenly available across the ranks of each occupation.

For engineers, the claim to authority through governance and supervision came with strains that engineers described as falling unevenly by seniority. The first ran through the developmental pipeline. Because execution had stopped signaling how much expertise had gone into a piece of code, the early-career work now being automated turned out to be load-bearing in a way the occupation had taken for granted. A technical architect with more than two decades of experience dismissed the idea that the junior stage could simply be skipped (SE25-02):

\begin{quote}
``Anybody that has been in a senior role on a software development project knows that you don't hire junior programmers because they're useful. You hire junior programmers so that in the hope that one day they become useful\ldots{} And you're never gonna get a senior programmer in any consistent way if you skip the junior stub.''
\end{quote}

The execution-heavy tasks were also the mechanism through which judgment accumulated, and automating them away threatened one of the field's traditional routes to producing its own future experts. A second strain came from overreliance. A senior backend engineer described AI as an amplifier of existing skill: ``you're a very good software engineer with AI, you can be very good. It's gonna multiply your goodness. But if you had no knowledge about this, the AI won't be able to help you much, because it's like multiplication by zero'' (SE25-09). The same engineer admitted his own dependence: ``Now I cannot imagine writing code without Chat GPT. There are some times Chat GPT was down\ldots{} I was not productive for half of the day.'' A third strain went to the credibility of oversight itself. Routinized checks supported the engineers' claim only as long as they caught what mattered, and the margin was thin. A veteran consultant recalled that out of ``1,000 lines of code that were generated, assisted, there were three problematic lines that caused massive problems,'' costing him a weekend ``chasing my tail'' (SE25-05).

Engineers' authority had become tethered to whether the surrounding oversight stayed credible enough to tell acceptable assistance from unreliable automation. Beneath that, a further question was already surfacing: whether the supervisory role itself would stay human. The agentic systems arriving by 2025 were edging into coordination and review. The head of AI practice at a consulting firm envisioned a crew of AI agents embedded in every project team, working under the surface, monitoring progress and advising what to prioritize (SE25-03). Engineers had located their authority a level above production, and the tools were now moving upward too.

For designers, the claim to authority through defining direction and evaluating outputs came under pressure from several directions at once. The most basic was the declining diagnostic value of the artifact. As the tools lowered the threshold for producing a prototype, the designer's role could expand and thin at the same time: ``designers will become more like PMs,'' one warned, and the role would ``expand, but also become shallower'' (UX25-09). A designer at a large software company put the structural version precisely (UX25-05). Once AI let the whole team generate prototypes, ``you probably need a designer to go from 70\% to 100\% good UX and good flow.'' The same designer could imagine engineers and product managers who ``don't come to designers, just use it to generate things.'' In this account, the designer's contribution shrank to the last stretch of quality, and others could skip even that stretch.

A second pressure landed on juniors, as a broken developmental pathway and as lost opportunities. One designer predicted that juniors ``are not going to be fit into `designer' category anymore'' (UX25-04). An early-career designer said, ``We will become UX engineers\ldots{} Overwhelming for juniors\ldots{} requirements for junior are high'' (UX25-13). A third pressure was the evaluation problem built into the new workflow. One designer described getting ``80\% fast and smoothly'' while the remaining 20\% ``takes 3 times longer'' (UX25-10), and that last part demanded exactly the expertise the tools had seemed to make unnecessary. A designer working in Lovable said he did not have ``full control of the details,'' found the results ``standard'' and ``convenient'' but ``dull, monotonous,'' and missed having ``dirty hands.'' In Figma, by contrast, he was ``in the driver's seat'' (UX25-04).

``Dirty hands'' named what was being lost in the move from craft to prompt: the tactile engagement that had been both the source of occupational knowledge and its visible evidence. Without it, authority had to be asserted through framing and evaluation rather than read off the artifact. A fourth pressure was homogenization. As tools trained on existing patterns became the default generator of first drafts, solutions converged toward the same plausible center. ``Homogenization definitely happens,'' a senior design specialist observed. It ``already happens before AI'' and is ``easier for usability, bad for creativity'' (UX25-19). If design standing had rested partly on producing what others could not easily generate, that distinctiveness was eroding through averaging, which raised the demand for new evaluation norms.

For journalists, the informal checking and early norm-setting through which they defended their authority in 2025 carried unresolved tensions of their own. Most centered on the gap between internal control and external trust. The first was a paradox of formalization. Clearer rules could reduce ambiguity, but they could also muddy responsibility when something went wrong. A senior editor of more than 20 years pressed on exactly this point (J25-03):

\begin{quote}
``Now imagine we create an official framework for collaboration between human journalists and GenAI. Let's say we even publish a clear policy about how GenAI shall be incorporated into teamwork. Then if a problem arises, who's accountable? The journalist might say, `I was just following the policy.' So where does that leave us?''
\end{quote}

The second tension was that internal routines depended on external reception they could not control. A newsroom could tighten review, restrict uses, demand more checking, and still not govern how readers read AI involvement once it surfaced. As one senior editor put it, ``the point is not whether we actually used AI in our work. The point is what readers think. Once readers believe something is AI-generated, or that we relied on AI, even if we did not, that kind of public opinion crisis can become very troublesome\ldots{} so we have to prevent any possible public crisis'' (J25-08). The third tension was that the three newsroom positions carried different risks. Senior managers answered for the outlet and worried about political and regulatory consequences, since in a tightly regulated media environment ``even small mistakes can become dangerous'' (J25-01). Editors answered for each published piece, approving drafts without knowing how much of the text GenAI had produced (J25-08). Reporters carried the most personal risk and had the least say: they decided daily whether to use GenAI, had no newsroom rule to point to, and expected any error to be traced back to them, as one senior editor observed of the reporters he supervised (J25-14). As a result, journalists' claim to authority came to depend on building traceability, disclosure, and other provenance-oriented governance around AI-assisted production. But however carefully AI use was managed inside the newsroom, legitimacy still had to be won in public, and so it remained contested, repeatedly re-adjudicated across organizational and public arenas.

These patterns reflected differences in emphasis rather than exclusive occupational responses. Although technical verification figured prominently in engineers' accounts, some also defended their expertise through interpretive contributions. One technical architect argued that when users ``can't fully articulate what it is they actually need,'' developing useful products still requires ``human empathy'' and ``getting feedback, adjusting, trying again'' (SE25-02). His account located an enduring need for human expertise in understanding and refining users' needs, not solely in checking generated code. Designers also invoked moral responsibilities when defining the role humans should retain. One designer assigned humans the tasks of setting ethical guidelines, considering technology's societal consequences, and retaining final responsibility for good and meaningful designs (UX23-07). This account extended the human contribution beyond framing and evaluation to responsibility for how technology affects people. The overlaps ran in other directions as well. Inspection appeared in all three occupations. Seven of the ten engineers interviewed in 2025 described reviewing, testing, or debugging generated code as the step that made it acceptable (e.g., SE25-07). Journalists said they had to ``check everything again and again'' (J25-13). Designers held that usability had to be established by testing with real users (UX23-14), a practice five of the 2025 designers followed when they put AI-built prototypes in front of users before relying on them. So did disclosure. A product manager rested his trust in engineers on transparency (SE25-08). A designer advised, ``Be transparent'' (UX25-05). Journalists described labeled sections for AI-assisted news, where, one said, ``readers tend to be more tolerant of AI use'' (J25-11).

What differed across occupations was less which practices members used than which of them the evaluators whose verdict counted most could observe: reviewing peers and clients for engineers, cross-functional stakeholders for designers, and readers for journalists. This difference helps explain the counterexamples. Engineers relied on documentation rather than direct inspection when AI-generated changes outran review, as with offshore partners whose 12 hours of AI-assisted development produced ``a very large scope of changes'' (SE25-10). Designers could demonstrate a claim when a prototype made their judgment visible. Nine of the 2025 designers described using an AI-built prototype to win assent from engineers or stakeholders. In one case, after a designer prototyped a feature that engineers had called too hard, the engineers built a proof of concept (UX25-10). Without such a demonstration, designers' claims often stalled: six of the 2025 designers described colleagues or founders treating designers as dispensable once anyone could generate a prototype (UX25-11, UX25-03). Journalists built inspectable records mainly for internal evaluators, such as a platform that let managers ``oversee how journalists use it'' (J25-02) or a policy that journalists ``could point to'' when problems occurred (J25-12). Readers saw at most a label, and, as one editor put it, ``The point is what readers think'' (J25-08). Where an organization controlled the evaluation, these practices hardened into shared standards: formal review gates for engineers and, in some newsrooms, disclosure expectations and labeled AI sections. None of the 2025 designers described a shared standard for showing the judgment behind AI-assisted work. The collective rules they reported governed other things. Two said their companies barred uploading existing designs or data to AI tools (UX25-04, UX25-05). Seven said an AI-built prototype could enter production only after passing engineering's own review (e.g., UX25-06). Disclosure of AI use remained an individual choice (UX25-05, UX25-14, UX25-21). Among designers, the pressure was instead for new evaluation norms (Appendix Table A2), and their claims were made, and contested, one encounter at a time.

Set against one another, the three occupations faced the same predicament but emphasized different grounds for defending their authority. Engineers defended authority through routinized checks, but that claim holds only as long as those instruments remain credible. Designers staked their standing on framing and evaluation, but that claim depends on expertise that no longer shows in the artifact being recognized and rewarded. Journalists emphasized provenance and disclosure, but their claim remains dependent on a public whose trust internal control can never simply manufacture. Across all three, participants described burdens falling particularly on juniors, cautious adopters, and frontline workers. Emerging expectations favored those already positioned to govern, frame, or vouch, and they threatened to narrow the path by which the next generation was supposed to earn the same standing. In these accounts, the artifact no longer reliably settles who is competent or who is to blame. What each occupational group is left defending, provisionally and unequally, is the credibility of the human judgment that now has to stand in its place.

\section{DISCUSSION}

Our study examined how occupational members construct and defend claims to occupational authority when GenAI challenges the evidentiary value of their core outputs. Before GenAI, evaluators in the three occupations we studied judged competence in large part through those outputs, alongside credentials and institutional backing. A deliverable that met occupational standards was taken to imply a competent person behind it, because meeting the standard usually required the expertise being judged. GenAI loosened this link. A model can now produce output of comparable surface quality with little human expertise behind it. The output alone no longer tells an evaluator who is competent or who should be trusted with the work. We asked what authority claims occupations construct once this happens, and why those claims differ across occupations in form and in the conditions members see as necessary for them to hold.

Our two waves of interviews traced what followed. In 2023, all three occupations were destabilized at once, but in different places. For engineers, the problem was evaluation: code that looked right could no longer be trusted to be right. For designers, it was visibility: the part of their work that could be shown was now cheap to generate, while the part that mattered most, knowing what to build and why, had never been visible. For journalists, it was trust: suspicion of machine involvement alone threatened credibility. By 2025, participants across the three occupations increasingly emphasized distinct forms of human contribution as grounds for defending their occupational authority. Engineers emphasized checking AI-assisted output and taking responsibility for its consequences (technical credentialing). Designers emphasized deciding what to build and judging whether generated output serves users (interpretive credentialing). Journalists emphasized demonstrating to the public how work is made (moral credentialing). These credentialing claims were closely tied to distinct understandings of accountability: in defending particular contributions as grounds for authority, members also articulated what they should remain answerable for. Engineers must show that their work can be audited, designers that it can be justified, and journalists that it can be defended in public. Three theoretical implications follow.

\subsection{From Task Displacement to the Legibility of Expertise}

Research on intelligent technologies at work has often asked whether machines displace or augment expert labor. Scholars have organized outcomes along an automation-augmentation axis (Raisch and Krakowski 2021), examined contests over algorithmic control (Kellogg et al. 2020), and traced how data-driven systems reorder whose knowledge counts and how experts weigh machine output against their own judgment (Faraj et al. 2018, Pachidi et al. 2021, Lebovitz et al. 2022, Anthony et al. 2023). A parallel economic literature ranks occupations by their task-level exposure to the technology's capabilities (Eloundou et al. 2024). The first qualitative studies of GenAI show it reorganizing the process of expert work, compressing creative production into a single negotiation between worker and model (Retkowsky et al. 2026). Much of this work compares what the machine can do with what the expert can do. Our findings point to a complementary question: what happens to the evidence of expertise when plausible output becomes cheap?

In members' accounts, what destabilized these occupations was cheap resemblance. The models did not need to exceed members' abilities; they needed only to produce, at low cost, work that an evaluator could not easily tell apart from expert work. Because a plausible output could now exist without the expertise it had usually implied, it settled less reliably the questions audiences had used it to settle, above all who is competent and who must answer. GenAI did not make human expertise less necessary; it made plausible work cheaper, and the burden of proof shifted from the output to the process behind it. The result is a doubt attaching to every deliverable about whether human expertise stands behind it, a doubt that operates even where occupational members remain fully involved and even where the tools disappoint. This doubt inverts the condition Rahman (2021) documents among platform workers. There, opaque algorithmic evaluation left workers unable to read the criteria by which they were judged; here, GenAI makes it harder for evaluators to read the expertise behind the work they judge. In both cases, what weakens is the machinery of recognition, not the capability of those being evaluated. The reframing also helps explain two patterns that capability alone does not. Veterans whose skills were untouched still described their standing as less secure, because the output through which those skills had been recognized said less about them. And members described destabilization even where the tools were unreliable, since unreliability deepened rather than dispelled the doubt.

This shift carries implications for theories of jurisdiction. In Abbott's (1988) account, jurisdictional contests unfold between occupations competing to link their expertise to valued problems. Sociologists of expertise have since widened the frame, treating expert authority as an accomplishment of networks of people, instruments, and institutional arrangements rather than of occupations alone (Eyal 2013, Huising 2015, Pakarinen and Huising 2025). Our cases point to a failure mode that neither tradition has emphasized. No rival occupation claimed the work; what weakened was the evidentiary link from output to person, without any competitor arriving to absorb the domain. Theories of jurisdiction therefore need to ask not only who controls a task but whether the evidence linking that task to an occupation's expertise still holds. Occupational vulnerability to general-purpose AI should therefore be assessed along two dimensions: task overlap, which exposure studies emphasize (Eloundou et al. 2024), and evidentiary dependence, the degree to which an occupation's standing rides on outputs a model can imitate. The second dimension may help explain why occupations with comparable task overlap can absorb the shock so differently. Occupational credentialing names members' efforts to repair that link: turning a claimed contribution into evidence an audience can evaluate, once the deliverable no longer supplies that evidence on its own. Sergeeva et al. (2026) argue that intelligent technologies install new epistemic regimes, grounding knowledge claims in statistical inference rather than embodied experience or disciplinary training. Our findings suggest a mirror movement inside occupations: as machine-made claims gain standing, occupational groups must construct new evidentiary regimes for human expertise or watch their own claims lose standing by default. Leonardi and Leavell (2026) identify a complementary erosion running through the audience: laypeople equipped with AI acquire an artificial certainty about their own judgment and defer less readily. Read together, the two mechanisms close in on the expert from both sides. The evidence behind expert work becomes harder to read at the very moment audiences feel less need to read it.

\subsection{Explaining Divergence: A Comparative Typology of Credentialing Modes}

Second, we develop a comparative typology of the modes through which occupational members re-articulate authority when the signs of expertise become unstable. Prior research on occupational responses to technology has largely followed a single occupation absorbing a single technology (Barley 1986, Nelson and Irwin 2014, Beane 2019, Vaast and Pinsonneault 2021). A single-occupation design cannot show why occupations confronting the same disruption rebuild authority in systematically different ways. Research on occupational mandates offers a partial resource: occupations construct mandates by articulating distinctive values, skills, and ethos (Nelsen and Barley 1997, Fayard et al. 2017). That literature, however, has centered on nascent occupations establishing a mandate for the first time, and says less about how established occupations repair a mandate whose evidentiary basis has weakened. Huising (2015) shows that professions produce relational authority through the everyday work they choose to keep. Our cases suggest an evidentiary counterpart: occupations sustain authority through the proof their remaining work lets them construct, and the same logic of consequential choice applies. What an occupation can evidence constrains what it can claim. Theories of occupational response to technology therefore need to ask not only which work an occupation keeps but what proof that work lets it offer, and to whom. The moral-credentials lens adds what the mandate literature leaves open: why members invested in evidence before anyone had questioned their work. Disclosure and documented review worked as credentials offered in advance, which made AI use acceptable to at least some evaluators (SE25-08, J25-11).

Our comparison yields three modes, which differ in what the claimed expertise concerns, how it is evaluated, and who controls the evaluation. Each mode installs a different test. Under technical credentialing, the test is inspection: a claim to expertise survives if the work behind it can be examined, confirmed, and traced to someone prepared to own its consequences. Under interpretive credentialing, the test is argument: the claim survives if its holder can give a persuasive account of why the work takes the form it does. Under moral credentialing, the test is belief: the claim survives if an external audience continues to accept the occupation's assurances about how the work was made. The modes were neither free choices nor properties of the technology, which our design held roughly constant. Each occupation emphasized the credential its existing evaluative infrastructure and legitimating audiences could still read. Software organizations already possessed an apparatus for adjudicating technical assertions, from code inspection to incident tracking, so engineers could attach their new claim to it. Designers had no equivalent apparatus for judgment; they had to put into words a form of thinking that had previously traveled silently inside the deliverable. Journalists could discipline machine use internally, yet the credential they needed was held by a public that no internal rule can bind. The same logic helps explain why the modes overlapped: members turned to other kinds of evidence when their most consequential evaluators could not observe the kind their occupation usually emphasized. The comparison also shows when credentialing moves beyond the single encounter that recent studies examine (Leonardi and Leavell 2026, Mayer et al. 2026). Where an organization could set rules for producing and showing evidence, members' practices became shared standards, such as review gates in engineering and disclosure rules and labeled AI sections in some newsrooms. Designers had few such standards and had to win each claim in the encounter where it was challenged, which helps explain why colleagues contested their claims so often.

These three modes are not, however, parallel categories. Technical and moral credentialing mark the two poles of a space defined by who can confirm the claim: at one pole, instruments the occupation's own organizations control; at the other, audiences no organization can bind. Interpretive credentialing occupies the hybrid ground between them, and its test faces both ways at once. A designer's justification had to survive inspection, since the design still had to demonstrably work for users by the old standards of usability and fit. It also had to be believed by stakeholders who never witnessed the judgment it reported. Designers were answerable in both registers while commanding the full apparatus of neither. No organizational instrument could confirm their judgment the way tests confirm code, and no institutional name could vouch for it the way a masthead vouches for a story.

The typology also addresses a further gap that motivated this study: the limited attention to how accountability shifts when occupations rebuild their authority under technological change. Work on sociotechnical assemblages has warned that when outputs emerge from entangled human and machine contributions, responsibility grows diffuse (Orlikowski and Scott 2014), is misattributed to whoever stands nearest the failure (Elish 2019), or is asymmetrically assigned to those least able to contest it (Curchod et al. 2020). At the occupational level, members described a different movement: responsibility neither dissolved nor landed by accident. In each occupation, the locus of accountability re-attached to where authority had moved. Once an occupation staked its authority on a new contribution, its members became answerable for exactly that contribution. Engineers who claimed standing through verification answered for the adequacy of the verification; designers who claimed standing through judgment answered for the judgment itself; and journalists who claimed standing through public trust answered before the public. We therefore argue that accountability under technological disruption should be theorized together with the reconfiguration of authority: in members' accounts, the new basis of authority also defined a new object of accountability. The credential that re-establishes what an occupation is recognized for is the same instrument through which its members show they can answer for the work. A settlement in which the two come apart, recognition without answerability or answerability without recognition, is unlikely to hold.

These findings also speak to the accountability literature on its own terms. Answerability takes plural forms and discourses (Sinclair 1995), can individualize or socialize responsibility depending on how the account is staged (Roberts 1991), and can be reconfigured by new audiences (Karunakaran et al. 2022). Our comparison adds an occupational patterning to this plurality: after the shock, each occupation settled into the form of accountability its structure made dischargeable. Engineers answered through procedure, embedding their accounts in test records and documented review; designers answered through justification, supplying the rationale behind generated artifacts; and journalists answered through public account-giving, explaining to readers how the work was made. Accountability also operated as a resource for authority rather than only as its price. In members' accounts, audiences continued to credit the expertise of the engineer who could show what had been checked, the designer who could articulate why the design took its form, and the journalist who could disclose how a story was produced. At the same time, our cases illustrate the limits of accountability that Messner (2009) theorizes. Designers were asked to justify a kind of judgment that resists full articulation, and journalists were answerable to a public whose verdict no account could compel. Where the demanded account outran the dischargeable one, authority stayed fragile. Pakarinen and Huising (2025) anticipated this strain: when expertise is produced relationally, the evidence resists extraction from the interactions that generated it. Accountability, in short, was both the engine of reconfiguration and the measure of its incompleteness.

\subsection{Provisional Settlements and Audience Legibility as the Condition of Durable Authority}

Third, we show that members experienced the reconfiguration of authority under GenAI as uneven and provisional rather than a clean restoration or wholesale displacement. Accounts of occupational adaptation often carry an implicit endpoint: the occupation redefines its mandate, absorbs the technology, and arrives at a new equilibrium (Nelson and Irwin 2014, Howard-Grenville et al. 2017). The credentialing claims we identified did not necessarily constitute stable settlements. Whether they would work depended on continuous efforts to make the claimed expertise legible to relevant audiences: the rebuilt expertise had to stay visible to, and accepted by, whoever evaluates the occupation's work. Audiences have long disciplined expert work (Christin 2020). GenAI reverses the direction of visibility: the question is no longer how workers see their audiences but whether audiences can still see the expertise in the work. The maintenance work our participants performed parallels what Leonardi and Leavell (2026) describe as modulation, tempering how machine output is presented so that audiences do not mistake surface for substance. Our framework suggests that how long credentialing claims last depends on who controls the means of evaluating the claimed expertise. Technical credentialing may be easier to substantiate when occupational members can draw on established instruments of verification. The designer's claim depends on others accepting testimony about thinking they never witnessed, which leaves it hostage to disputes over authorship and credit. The journalist's claim rests with outsiders who owe the occupation nothing, cannot observe the checking that precedes publication, and are free to disbelieve any assurance about it. We propose that this ordering reflects position rather than empirical accident. Authority is most secure at the technical pole, where the occupation controls confirmation; least secure at the moral pole, where confirmation belongs to outsiders; and unstable on the hybrid ground between, where a claim must pass both tests with only partial command of either apparatus. Where the discharge of responsibility can be demonstrated, authority firms; where it must be taken on faith, authority remains on loan.

The provisionality was also stratified within each occupation. Members described the costs of upkeep as regressive, taxing most heavily those with the least standing to shape the new terms: newcomers, hesitant adopters, the rank and file. More consequentially, the tasks GenAI absorbed had quietly served a second function. Routine production was also apprenticeship, the practice through which occupational judgment had been formed. New technologies can separate legitimate participation from skill development (Bailey and Barley 2011, Beane 2019), even when senior members rebuild expertise through inverted apprenticeship (Beane and Anthony 2024). Early evidence on GenAI shows juniors poorly positioned to broker the new technology safely (Kellogg et al. 2025). Our findings extend the concern from individual skill acquisition to occupational reproduction. Each settlement re-anchors authority in forms of judgment that the remaining pathways may no longer reliably cultivate, so the occupations risk consuming the apprenticeship that produced their current experts. A credentialing mode that cannot generate its own next credentialed cohort is stable only for the generation that negotiated it.

Finally, the settlements share a structural feature that bounds their durability from above. In each occupation, authority survived by relocating upward, away from making the deliverable and toward governing, appraising, or vouching for its making. Yet that higher ground is itself becoming reachable. The agentic systems entering use as our fieldwork closed were beginning to take on coordination and quality assessment, the very activities into which authority had withdrawn. Should they succeed there, the doubt we have described may reopen one level up, and the cycle may run again. Occupational credentialing under general-purpose AI is therefore better theorized as a recurring accomplishment than as a one-time repair: each reconfiguration defines the terrain on which the next disruption unfolds.

\subsection{Practical Implications}

Our findings also carry implications for managers, professional bodies, and newsroom leaders. First, organizations that want AI-assisted work to be trusted can make the checking visible. In our engineering cases, review gates and documentation gave evaluators something to inspect, and a product manager tied his trust to engineers' disclosure (SE25-08). Second, designers lacked any shared way to show the judgment behind AI-built prototypes, so each designer argued that case alone. Shared critique formats or design-rationale records could give designers the kind of evidence engineers already had. Third, newsroom AI policies cut both ways. Journalists without a policy expected blame to fall on them (J25-12), yet editors worried that formal rules could blur who was responsible (J25-03). Policies may work best when they say who answers for what. Finally, organizations that automate junior tasks should protect other routes through which newcomers build judgment. The settlements we observed depend on a next generation that can still earn the same standing.

\subsection{Boundary Conditions and Transferability}

The framework should apply where three scope conditions hold: occupational authority is anchored in inspectable outputs, the technology automates core production rather than peripheral tasks, and the quality of the output matters beyond the practitioner's own desk. Law and accounting are near cases, since both attach occupational standing to documents that models can now draft to a plausible standard. Rather than treating each such occupation as a fresh case, the typology offers a diagnostic: ask how the occupation's output certified expertise before the shock, and to whom its members answer. Outputs that proved themselves in use point toward technical credentialing and contests over inspection; outputs that concealed the reasoning behind them point toward interpretive credentialing and contests over justification; outputs whose credibility was borrowed from an institution point toward moral credentialing and contests over public defense. Hybrid claims should be expected in occupations whose outputs had certified expertise in more than one register. Our designers, answerable at once for the product and for the rationale behind it, exemplify one such position.

The framework applies more weakly where its scope conditions fail. In embodied and relational work, such as surgery, caregiving, or the skilled trades, standing rests substantially on physical presence and situated performance. There, the output carries less of the evidentiary load, and its automation matters less for authority. Occupations protected by licensure present a different boundary: formal certification may buffer the informal dynamics we describe, or may itself come under pressure when the licensed activity no longer distinguishes its holders. How formal and informal credentialing interact once outputs can be cheaply imitated merits direct study.

\subsection{Limitations and Future Research}

Our study has limitations that chart directions for future work. First, interview data capture how members constructed authority claims; audiences' uptake of those claims is inferred from members' accounts. Because we theorize audience legibility as the condition of durable authority, research that studies audiences directly would test the framework at its most consequential joint. Such research could examine, for instance, how hiring managers evaluate portfolios or how readers respond to disclosure. Second, our interviews capture occupational members' accounts at two periods but do not establish whether their credentialing claims gained sustained recognition or produced enduring changes in occupational authority. Longitudinal follow-up could show whether the modes consolidate, hybridize, or give way as agentic systems reach the supervisory level. Third, our participants were pooled across organizations, sectors, and regions; designs that vary institutional context could show how regulation, labor markets, and organizational form shape which modes are available and to whom. Fourth, because the 2025 designers were selected for hands-on experience with AI coding agents, their accounts likely overrepresent early adopters. Samples that include designers who use the tools sparingly or not at all could show whether interpretive credentialing looks different among them. Finally, how occupations rebuild developmental pathways when the tasks that once trained judgment are the tasks now automated may decide whether any of the settlements we describe outlasts the cohort that negotiated them.

\section{CONCLUSION}

Occupational authority has never been a possession; it is an ongoing achievement of keeping expertise recognizable, assessable, and defensible to those who rely on it. GenAI exposed how much of that achievement had rested on the deliverable, and, in our participants' accounts, how quickly it unravels when the deliverable goes mute about its maker. Rather than simply conceding their authority to GenAI, occupational members sought to defend their standing by emphasizing contributions they viewed as difficult to replace. The grounds for these claims reflected the occupational structures through which expertise had historically been evaluated and recognized. In every case, the rebuilt claim was inseparable from a rebuilt answerability. Each proposed basis of authority came with an account of what members should remain answerable for, which made accountability central to how they sought to establish the credibility of their expertise. Yet every rebuilt position is held on loan, renewed through practices that demand upkeep, honored only while the relevant audience keeps reading them, and only for as long as each occupation can still train the judgment its new credential requires. Each occupation kept its footing by stepping up a rung, and the systems that unsettled it are climbing behind. The occupations that endure, we suspect, will be those that can rebuild the evidence of expertise faster than technology can dissolve it.

\clearpage
\section{Appendix}

\noindent This appendix provides supporting material. Table A1 compares the three occupational cases and the data collected in each. Table A2 presents the comparative framework. Table A3 provides additional supporting quotations for each construct. Table A4 lists all participants, and Table A5 summarizes recruitment and repeat participation by occupation and wave. The interview protocol follows. Participant codes combine occupation (SE, UX, J), interview wave (23, 25), and participant number.

{\footnotesize\setlength{\tabcolsep}{4pt}\renewcommand{\arraystretch}{1.15}
\begin{longtable}{|p{0.1908\tw}|p{0.2459\tw}|p{0.2426\tw}|p{0.2476\tw}|}
\multicolumn{4}{@{}p{\tw}@{}}{\normalsize \textbf{Table A1. Comparison of the Three Occupational Cases}}\\*[3pt]
\hline
\multicolumn{1}{|>{\columncolor[gray]{0.85}}p{0.1908\tw}|}{\raggedright } & \multicolumn{1}{>{\columncolor[gray]{0.85}}p{0.2459\tw}|}{\centering \textbf{Software Engineers}} & \multicolumn{1}{>{\columncolor[gray]{0.85}}p{0.2426\tw}|}{\centering \textbf{UX Designers}} & \multicolumn{1}{>{\columncolor[gray]{0.85}}p{0.2476\tw}|}{\centering \textbf{Journalists}} \tabularnewline
\hline
\endfirsthead
\hline
\multicolumn{1}{|>{\columncolor[gray]{0.85}}p{0.1908\tw}|}{\raggedright } & \multicolumn{1}{>{\columncolor[gray]{0.85}}p{0.2459\tw}|}{\centering \textbf{Software Engineers}} & \multicolumn{1}{>{\columncolor[gray]{0.85}}p{0.2426\tw}|}{\centering \textbf{UX Designers}} & \multicolumn{1}{>{\columncolor[gray]{0.85}}p{0.2476\tw}|}{\centering \textbf{Journalists}} \tabularnewline
\hline
\endhead
\multicolumn{4}{|>{\columncolor[gray]{0.85}}p{0.9810\tw}|}{\centering \textbf{Similarities}} \tabularnewline
\hline
\multicolumn{1}{|p{0.1908\tw}|}{\centering \textbf{Core work product}} & \multicolumn{1}{p{0.2459\tw}|}{\centering Working code that runs and ships} & \multicolumn{1}{p{0.2426\tw}|}{\centering Interfaces and prototypes embodying craft and user judgment} & \multicolumn{1}{p{0.2476\tw}|}{\centering Verified stories published under a byline} \tabularnewline
\hline
\multicolumn{1}{|p{0.1908\tw}|}{\centering \textbf{Nature of GenAI disruption}} & \multicolumn{3}{p{0.7722\tw}|}{\centering GenAI directly automated core artifact production in 2023; AI-assisted work consolidated into recognizable workflows by 2025} \tabularnewline
\hline
\multicolumn{1}{|p{0.1908\tw}|}{\centering \textbf{Stakes of output}} & \multicolumn{1}{p{0.2459\tw}|}{\centering Failures propagate into production systems and client deliverables} & \multicolumn{1}{p{0.2426\tw}|}{\centering Failures reach the end users of the product} & \multicolumn{1}{p{0.2476\tw}|}{\centering Failures reach the reading public and erode trust} \tabularnewline
\hline
\multicolumn{4}{|>{\columncolor[gray]{0.85}}p{0.9810\tw}|}{\centering \textbf{Differences leveraged for theory building}} \tabularnewline
\hline
\multicolumn{1}{|p{0.1908\tw}|}{\centering \textbf{How competence was evaluated before GenAI}} & \multicolumn{1}{p{0.2459\tw}|}{\centering Testing whether systems run and ship} & \multicolumn{1}{p{0.2426\tw}|}{\centering Persuading stakeholders of the judgment behind a design} & \multicolumn{1}{p{0.2476\tw}|}{\centering Editorial checks backed by the newsroom's institutional credibility} \tabularnewline
\hline
\multicolumn{1}{|p{0.1908\tw}|}{\centering \textbf{Audience of accountability}} & \multicolumn{1}{p{0.2459\tw}|}{\centering Technical peers and clients who can inspect the work} & \multicolumn{1}{p{0.2426\tw}|}{\centering Cross-functional stakeholders who must be persuaded of the judgment behind the work} & \multicolumn{1}{p{0.2476\tw}|}{\centering An anonymous public that judges the work and the manner of its making} \tabularnewline
\hline
\multicolumn{1}{|p{0.1908\tw}|}{\centering \textbf{Organizational embedding}} & \multicolumn{1}{p{0.2459\tw}|}{\centering Employed within engineering organizations} & \multicolumn{1}{p{0.2426\tw}|}{\centering Positioned between engineering, product, and business functions} & \multicolumn{1}{p{0.2476\tw}|}{\centering Individual standing inseparable from the newsroom's institutional credibility} \tabularnewline
\hline
\multicolumn{4}{|>{\columncolor[gray]{0.85}}p{0.9810\tw}|}{\centering \textbf{Data collection}} \tabularnewline
\hline
\multicolumn{1}{|p{0.1908\tw}|}{\centering \textbf{Semi-structured interviews}} & \multicolumn{1}{p{0.2459\tw}|}{\centering 15 (Feb--Mar 2023; SE23-01 to SE23-15); 10 (Feb--Mar 2025; SE25-01 to SE25-10; all interviewed in both waves)} & \multicolumn{1}{p{0.2426\tw}|}{\centering 20 (Apr--Jul 2023; UX23-01 to UX23-20); 22 (Apr--Jun 2025; UX25-01 to UX25-22; no repeat participants)} & \multicolumn{1}{p{0.2476\tw}|}{\centering 26 (Apr--Jul 2023; J23-01 to J23-26); 27 (Apr--Jul 2025; J25-01 to J25-27; 17 interviewed in both waves)} \tabularnewline
\hline
\multicolumn{1}{|p{0.1908\tw}|}{\centering \textbf{Participant roles}} & \multicolumn{1}{p{0.2459\tw}|}{\centering Backend and full-stack engineers, technical and solutions architects, consultants, product managers} & \multicolumn{1}{p{0.2426\tw}|}{\centering UX designers from startups to Big Tech enterprises across Europe, the United States, and Asia} & \multicolumn{1}{p{0.2476\tw}|}{\centering Frontline reporters, editors, and senior newsroom managers} \\*
\hline
\end{longtable}}

\noindent Note. Rows under ``Differences leveraged for theory building'' describe how each occupation's work was evaluated before GenAI. We used these differences to select the cases; they are not findings. Members of all three occupations drew on more than one credentialing mode (see Findings).

{\footnotesize\setlength{\tabcolsep}{4pt}\renewcommand{\arraystretch}{1.15}
\begin{longtable}{|p{0.1691\tw}|p{0.2259\tw}|p{0.2560\tw}|p{0.2760\tw}|}
\multicolumn{4}{@{}p{\tw}@{}}{\normalsize \textbf{Table A2. Occupational Authority and Accountability under GenAI: Comparative Framework}}\\*[3pt]
\hline
\multicolumn{1}{|>{\columncolor[gray]{0.85}}p{0.1691\tw}|}{\raggedright \textbf{Theoretical Construct}} & \multicolumn{1}{>{\columncolor[gray]{0.85}}p{0.2259\tw}|}{\raggedright \textbf{Software Engineers}} & \multicolumn{1}{>{\columncolor[gray]{0.85}}p{0.2560\tw}|}{\raggedright \textbf{UX Designers}} & \multicolumn{1}{>{\columncolor[gray]{0.85}}p{0.2760\tw}|}{\raggedright \textbf{Journalists}} \tabularnewline
\hline
\endfirsthead
\hline
\multicolumn{1}{|>{\columncolor[gray]{0.85}}p{0.1691\tw}|}{\raggedright \textbf{Theoretical Construct}} & \multicolumn{1}{>{\columncolor[gray]{0.85}}p{0.2259\tw}|}{\raggedright \textbf{Software Engineers}} & \multicolumn{1}{>{\columncolor[gray]{0.85}}p{0.2560\tw}|}{\raggedright \textbf{UX Designers}} & \multicolumn{1}{>{\columncolor[gray]{0.85}}p{0.2760\tw}|}{\raggedright \textbf{Journalists}} \tabularnewline
\hline
\endhead
\multicolumn{1}{|p{0.1691\tw}|}{\raggedright \textbf{Basis of Occupational Authority}\par \textbf{Pre-GenAI:} Traditional occupational authority\par \textbf{2023:} Destabilized authority under GenAI shock\par \textbf{2025:} Emerging credentialing claims and practices} & \multicolumn{1}{p{0.2259\tw}|}{\raggedright \textbf{Pre-GenAI:} Authority grounded in building and reliably operating technical systems.} & \multicolumn{1}{p{0.2560\tw}|}{\raggedright \textbf{Pre-GenAI:} Authority grounded in craft execution combined with design judgment and empathy.} & \multicolumn{1}{p{0.2760\tw}|}{\raggedright \textbf{Pre-GenAI:} Authority grounded in editorial judgment and institutional credibility.} \tabularnewline
\cline{2-4}
\multicolumn{1}{|p{0.1691\tw}|}{} & \multicolumn{1}{p{0.2259\tw}|}{\raggedright \textbf{2023:} GenAI encroaches on core coding labor, partially automating production and rendering expertise less legible as code becomes increasingly machine-mediated. Authority destabilizes as execution is no longer a clear marker of competence.} & \multicolumn{1}{p{0.2560\tw}|}{\raggedright \textbf{2023:} Generative tools challenge craft centrality. Seniors defend originality and taste; juniors experience deskilling anxiety. Authority becomes internally stratified and contested as execution is partially automated but evaluation remains human.} & \multicolumn{1}{p{0.2760\tw}|}{\raggedright \textbf{2023:} GenAI enters newsrooms as assistive tools for drafting, summarization, and research, encroaching on core writing labor. Journalists face workflow disruption, limited influence over technology, and heightened anxiety about accuracy, attribution, and displacement. Occupational authority becomes externally scrutinized as audiences begin to question authenticity and trust.} \tabularnewline
\cline{2-4}
\multicolumn{1}{|p{0.1691\tw}|}{} & \multicolumn{1}{p{0.2259\tw}|}{\raggedright \textbf{2025:} Members increasingly emphasized supervision, verification, debugging, and responsibility for downstream consequences as grounds for professional authority. ``Responsible AI use'' became a professionalism marker, though legitimacy depended on maintaining credible oversight infrastructures.} & \multicolumn{1}{p{0.2560\tw}|}{\raggedright \textbf{2025:} Members increasingly claimed professional authority through intention-setting, problem framing, and evaluative judgment over generated outputs. Ownership and credit debates intensified around who ``authored'' versus who executed. The reconfiguration remained fragile as artifacts became less diagnostic of expertise.} & \multicolumn{1}{p{0.2760\tw}|}{\raggedright \textbf{2025:} Members emphasized collective guardrails, disclosure norms, and provenance practices as evidence of professional responsibility and grounds for claims to authority. Legitimacy became increasingly tied to sustaining institutional credibility under AI-assisted production, yet was repeatedly re-adjudicated across organizational and public arenas.} \tabularnewline
\hline
\multicolumn{1}{|p{0.1691\tw}|}{\raggedright \textbf{Locus of Accountability}\par \textit{How occupational groups justify where accountability lies after GenAI}} & \multicolumn{1}{p{0.2259\tw}|}{\raggedright Accountability centers on technical expertise (technical credentialing): verification, oversight, and responsibility for downstream system behavior. Authority follows those who can audit, validate, and assume liability for AI-assisted outputs.\par \textit{Who can audit? \textrightarrow{} technical audit}} & \multicolumn{1}{p{0.2560\tw}|}{\raggedright Accountability becomes interpretive and negotiated (interpretive credentialing): designers answer both for the usability and fit of the product and for the rationale and values behind it. Responsibility shifts toward defending rationale rather than producing artifacts.\par \textit{Who can justify? \textrightarrow{} interpretive justification}} & \multicolumn{1}{p{0.2760\tw}|}{\raggedright Accountability centers on public trust, occupational ethics, and transparency norms (moral credentialing). Informal or private AI use generates hidden verification labor, reinforcing responsibility while complicating visibility of expertise.\par \textit{Who can defend publicly? \textrightarrow{} public defense}} \tabularnewline
\hline
\multicolumn{1}{|p{0.1691\tw}|}{\raggedright \textbf{Continued Authority and Accountability Challenges}\par \textit{How authority remains impacted by GenAI}} & \multicolumn{1}{p{0.2259\tw}|}{\raggedright Recomposition of expertise toward governance and supervision; tightening of internal control through routinized checks; provisional reconfiguration of authority as long as instrumented accountability remains credible.} & \multicolumn{1}{p{0.2560\tw}|}{\raggedright De-legibility of expertise as artifacts become less diagnostic; reallocation of credit/ownership toward framing and intention; pressure for new evaluation norms as work shifts toward rapid validation.} & \multicolumn{1}{p{0.2760\tw}|}{\raggedright Institutionalization of provenance governance (traceability/disclosure infrastructures); tight coupling of internal standards to external trust; persistent contestation as legitimacy is repeatedly re-adjudicated across organizational and public arenas.} \\*
\hline
\end{longtable}}

\noindent \textbf{Note.} Each mode is defined on the same three dimensions. Technical: whether AI-assisted work functions; evaluated by inspection; controlled by the occupation's own organizations. Interpretive: the judgment behind the work; evaluated by argument; controlled by stakeholders who must be persuaded. Moral: how the work was made; evaluated by belief in the occupation's assurances; controlled by outside audiences. Columns report the mode each occupation emphasized; members of all three occupations also drew on the other modes.

{\footnotesize\setlength{\tabcolsep}{4pt}\renewcommand{\arraystretch}{1.15}
\begin{longtable}{|p{0.1724\tw}|p{0.2393\tw}|p{0.2459\tw}|p{0.2693\tw}|}
\multicolumn{4}{@{}p{\tw}@{}}{\normalsize \textbf{Table A3. Supporting Evidence}}\\*[3pt]
\hline
\multicolumn{1}{|>{\columncolor[gray]{0.85}}p{0.1724\tw}|}{\raggedright \textbf{Theoretical Construct}} & \multicolumn{1}{>{\columncolor[gray]{0.85}}p{0.2393\tw}|}{\raggedright \textbf{Software Engineers}} & \multicolumn{1}{>{\columncolor[gray]{0.85}}p{0.2459\tw}|}{\raggedright \textbf{UX Designers}} & \multicolumn{1}{>{\columncolor[gray]{0.85}}p{0.2693\tw}|}{\raggedright \textbf{Journalists}} \tabularnewline
\hline
\endfirsthead
\hline
\multicolumn{1}{|>{\columncolor[gray]{0.85}}p{0.1724\tw}|}{\raggedright \textbf{Theoretical Construct}} & \multicolumn{1}{>{\columncolor[gray]{0.85}}p{0.2393\tw}|}{\raggedright \textbf{Software Engineers}} & \multicolumn{1}{>{\columncolor[gray]{0.85}}p{0.2459\tw}|}{\raggedright \textbf{UX Designers}} & \multicolumn{1}{>{\columncolor[gray]{0.85}}p{0.2693\tw}|}{\raggedright \textbf{Journalists}} \tabularnewline
\hline
\endhead
\multicolumn{1}{|p{0.1724\tw}|}{\raggedright \textbf{Basis of Occupational Authority}\par \textbf{Pre-GenAI:} Traditional occupational authority\par \textbf{2023:} Destabilized authority under GenAI shock\par \textbf{2025:} Emerging credentialing claims and practices} & \multicolumn{1}{p{0.2393\tw}|}{\raggedright \textbf{Pre-GenAI:}\par ``We were relying on some developers, and one of them in particular had done nothing for an entire sprint block plus. I wasn't in a position to review what he was doing until it was too late, and that severely jeopardized our ability to deliver. The only way we were able to recover was by me and another senior dev picking up the slack, covering for the work that hadn't been done, and just pulling it out. And it worked.'' (SE23-02)} & \multicolumn{1}{p{0.2459\tw}|}{\raggedright \textbf{Pre-GenAI:}\par ``Design is creating things from scratch; you need to understand users\ldots{} design needs to identify problems.'' (UX23-01)\par ``Humans are thinkers, have emotions, sentiments, who try to understand users, which is irreplaceable by AI.'' (UX23-04)} & \multicolumn{1}{p{0.2693\tw}|}{\raggedright \textbf{Pre-GenAI:}\par ``Journalism is a serious profession. You know what journalistic professionalism is, right? Journalism undergraduates all have to study it. You need professional training, and you have to be responsible to your readers. You can't just mess around.'' (J23-03)} \tabularnewline
\cline{2-4}
\multicolumn{1}{|p{0.1724\tw}|}{} & \multicolumn{1}{p{0.2393\tw}|}{\raggedright \textbf{2023:}\par ``I've played with ChatGPT recently, because it was in the news and everyone's talking about it. The results are a lot of confident, but wrong answers to a lot of queries. Somebody asked it, what's the last digit of pi, and it confidently replied that the last digit of pi is nine. And then it showed an example of pi that didn't end in nine.'' (SE23-12)\par ``My worry about AI in a situation like this is that while maybe 90 or 95\% of the time it could add a lot of value, the other 5\% of the time it could be grossly wrong.'' (SE23-12)} & \multicolumn{1}{p{0.2459\tw}|}{\raggedright \textbf{2023:}\par ``Designers feel rewarded to fill in the blank canvas; now designers become the editor, not the superpower who fills in the blank canvas.'' (UX23-08)\par ``AI can be a design assistant; companies will hire less junior designers, and the requirements might change.'' (UX23-13)} & \multicolumn{1}{p{0.2693\tw}|}{\raggedright \textbf{2023:}\par ``AI is really convenient. Reading documents, summarizing meeting notes. It's useful for all of that. I started using AI pretty early on. But it also hallucinates a lot, so you have to use it carefully.'' (J23-24)} \tabularnewline
\cline{2-4}
\multicolumn{1}{|p{0.1724\tw}|}{} & \multicolumn{1}{p{0.2393\tw}|}{\raggedright \textbf{2025:}\par ``I think it's fine as long as you don't just use it and then not review what it's doing. Whatever it does produce, it's up to you, the person, to look over it and make sure that it's tested out, stress tested, debugged.'' (SE25-07)\par ``In the pull request process that we have in coding, there's already at least two-factor there, where you need to check the code before it goes into the master branch\ldots{} I haven't come across my colleagues not able to explain the code generated by an AI.'' (SE25-09)\par ``The question I have is, would we feel comfortable starting to generate generated code with edits, and what are the rules around that\ldots{} All that is possible. It's just, how do we ensure code deliverable quality and ownership of IP is all intact.'' (SE25-06)} & \multicolumn{1}{p{0.2459\tw}|}{\raggedright \textbf{2025:}\par ``Some designers can be replaced; you don't need humans to do basic, well-defined stuff. The designer becomes more the decision maker and the judgementor, like two hundred years ago: making the bulb logics, not making the bulb.'' (UX25-06)\par ``Still it is my work, because I am the one who provides the idea; AI is the tool to realize my idea. I want to have whole agency over the ideas; the content, interactions, specifications have to be defined by me. If people use other people's ideas, designer references, the ownership blurs.'' (UX25-07)} & \multicolumn{1}{p{0.2693\tw}|}{\raggedright \textbf{2025:}\par ``A lot of newsrooms are thinking about AI innovation. They hope AI can empower the traditional journalism industry. But empower it how, exactly? I don't think anyone has a very clear answer yet.'' (J25-08)\par ``Some newsrooms make a big public statement about rejecting AI, but that's really hard to do. Reporters on the ground are going to use it anyway. How do you manage that? How do you stop them? You can't. In the end, you still have to deal with the real-world problems of AI. You can't just say, `Don't use it,' and expect everyone to stop.'' (J25-10)} \tabularnewline
\hline
\multicolumn{1}{|p{0.1724\tw}|}{\raggedright \textbf{Locus of Accountability}\par \textit{How occupational groups justify where accountability lies after GenAI}} & \multicolumn{1}{p{0.2393\tw}|}{\raggedright ``If there's a marginal error, then fine; if it's bigger, I would blame the person. Just let me know, is this generated? Great, no problems with that. But you need to understand this is not correct\ldots{} The human element will be the quality check; that's a for-sure task\ldots{} If there were issues, then I ask the person who created the deliverable how it came about, and was it checked?'' (SE25-06)\par ``If you use AI or use anything else, as long as you can explain what you did and understand all the implications of the product that you turn around and deliver to everybody else, I think it's absolutely unimportant how you came to put it together.'' (SE25-02)} & \multicolumn{1}{p{0.2459\tw}|}{\raggedright ``I used a tool to create this thing, and maybe that diminishes your status as the creative genius behind something, or the status of the designer of it being original. But if you're gonna use it, I think you probably have to say that you're using it, as a transparency thing.'' (UX23-17)} & \multicolumn{1}{p{0.2693\tw}|}{\raggedright ``More and more members of the public are especially alert to AI-written news stories. AI-generated news has a really bad reputation. A lot of fake news has spread this way over the past two years. No one dares to use news directly generated by AI. That would be terrifying. At most, journalists use AI to assist with writing, like analyzing materials or doing some initial brainstorming. But what exactly gets written, and how the final piece is reviewed, still has to go through editors, sometimes even through the whole newsroom's editorial meeting.'' (J25-13)} \tabularnewline
\hline
\multicolumn{1}{|p{0.1724\tw}|}{\raggedright \textbf{Continued Authority and Accountability Challenges}\par \textit{How authority remains impacted by GenAI}} & \multicolumn{1}{p{0.2393\tw}|}{\raggedright ``You have to adopt it, no matter what; it's just going to be part of life. But how do you get from junior to senior? I can look at something and read a prompt response and go, I don't think so. Is that intuition? Is that experience? For the younger generation just starting, who don't have the experience, they're going to have to know: don't just take the answer. You have to test around it\ldots{} and then make mistakes. And are those mistakes more costly than not?'' (SE25-06)} & \multicolumn{1}{p{0.2459\tw}|}{\raggedright ``Before, 80\% good required the designer to be an expert; your existing skills, aesthetics, tastes, UX need to be very good. AI can be mediocre, or above mediocre; the company may require less people, the market is competitive. You need to know what is good, taste, and know how to make AI implement it.'' (UX25-10)} & \multicolumn{1}{p{0.2693\tw}|}{\raggedright ``I think the public will become more and more sensitive to this issue: AI's involvement in news production. A lot of newsrooms have really damaged their own reputation recently. Hallucinations, false information, there are just too many cases to count. Even many very well-known journalists have been caught up in these kinds of scandals. That has made the whole journalism industry extremely sensitive about this. We have to be very, very careful.'' (J25-16)} \\*
\hline
\end{longtable}}

\noindent Note. Quotations are grouped by the constructs that organize the Findings and by period. Quotations illustrate the mode each occupation emphasized; members of all three occupations also drew on the other modes.

{\footnotesize\setlength{\tabcolsep}{4pt}\renewcommand{\arraystretch}{1.15}
\begin{longtable}{|p{0.1422\tw}|p{0.0781\tw}|p{0.3640\tw}|p{0.3427\tw}|}
\multicolumn{4}{@{}p{\tw}@{}}{\normalsize \textbf{Table A4. Participant Information}}\\*[3pt]
\multicolumn{4}{@{}p{\tw}@{}}{\normalsize \textbf{\textit{Software engineers}}}\\*[3pt]
\hline
\multicolumn{1}{|>{\columncolor[gray]{0.85}}p{0.1422\tw}|}{\centering \textbf{Participant code}} & \multicolumn{1}{>{\columncolor[gray]{0.85}}p{0.0781\tw}|}{\centering \textbf{Wave}} & \multicolumn{1}{>{\columncolor[gray]{0.85}}p{0.3640\tw}|}{\centering \textbf{Position and seniority}} & \multicolumn{1}{>{\columncolor[gray]{0.85}}p{0.3427\tw}|}{\centering \textbf{Organizational context}} \tabularnewline
\hline
\endfirsthead
\hline
\multicolumn{1}{|>{\columncolor[gray]{0.85}}p{0.1422\tw}|}{\centering \textbf{Participant code}} & \multicolumn{1}{>{\columncolor[gray]{0.85}}p{0.0781\tw}|}{\centering \textbf{Wave}} & \multicolumn{1}{>{\columncolor[gray]{0.85}}p{0.3640\tw}|}{\centering \textbf{Position and seniority}} & \multicolumn{1}{>{\columncolor[gray]{0.85}}p{0.3427\tw}|}{\centering \textbf{Organizational context}} \tabularnewline
\hline
\endhead
\multicolumn{1}{|p{0.1422\tw}|}{\centering SE23-01} & \multicolumn{1}{p{0.0781\tw}|}{\centering 2023} & \multicolumn{1}{p{0.3640\tw}|}{\centering Senior product engineer} & \multicolumn{1}{p{0.3427\tw}|}{\centering Startup; freelance via project-based software firm} \tabularnewline
\hline
\multicolumn{1}{|p{0.1422\tw}|}{\centering SE23-02} & \multicolumn{1}{p{0.0781\tw}|}{\centering 2023} & \multicolumn{1}{p{0.3640\tw}|}{\centering Technical architect} & \multicolumn{1}{p{0.3427\tw}|}{\centering Freelance via project-based software firm} \tabularnewline
\hline
\multicolumn{1}{|p{0.1422\tw}|}{\centering SE23-03} & \multicolumn{1}{p{0.0781\tw}|}{\centering 2023} & \multicolumn{1}{p{0.3640\tw}|}{\centering Independent product and program management consultant} & \multicolumn{1}{p{0.3427\tw}|}{\centering Independent consulting} \tabularnewline
\hline
\multicolumn{1}{|p{0.1422\tw}|}{\centering SE23-04} & \multicolumn{1}{p{0.0781\tw}|}{\centering 2023} & \multicolumn{1}{p{0.3640\tw}|}{\centering Product manager and agile coach} & \multicolumn{1}{p{0.3427\tw}|}{\centering Freelance via project-based software firm; startups} \tabularnewline
\hline
\multicolumn{1}{|p{0.1422\tw}|}{\centering SE23-05} & \multicolumn{1}{p{0.0781\tw}|}{\centering 2023} & \multicolumn{1}{p{0.3640\tw}|}{\centering Technology consultant and technical program manager} & \multicolumn{1}{p{0.3427\tw}|}{\centering Own consulting company; clients from startups to Fortune 500} \tabularnewline
\hline
\multicolumn{1}{|p{0.1422\tw}|}{\centering SE23-06} & \multicolumn{1}{p{0.0781\tw}|}{\centering 2023} & \multicolumn{1}{p{0.3640\tw}|}{\centering Delivery executive (VP of customer success)} & \multicolumn{1}{p{0.3427\tw}|}{\centering Headquarters staff of a project-based software firm} \tabularnewline
\hline
\multicolumn{1}{|p{0.1422\tw}|}{\centering SE23-07} & \multicolumn{1}{p{0.0781\tw}|}{\centering 2023} & \multicolumn{1}{p{0.3640\tw}|}{\centering Consultant and architect on a legacy-system modernization} & \multicolumn{1}{p{0.3427\tw}|}{\centering Consulting via project-based software firm} \tabularnewline
\hline
\multicolumn{1}{|p{0.1422\tw}|}{\centering SE23-08} & \multicolumn{1}{p{0.0781\tw}|}{\centering 2023} & \multicolumn{1}{p{0.3640\tw}|}{\centering Solutions engineering manager, former engagement manager} & \multicolumn{1}{p{0.3427\tw}|}{\centering Headquarters staff of a project-based software firm} \tabularnewline
\hline
\multicolumn{1}{|p{0.1422\tw}|}{\centering SE23-09} & \multicolumn{1}{p{0.0781\tw}|}{\centering 2023} & \multicolumn{1}{p{0.3640\tw}|}{\centering Software engineer} & \multicolumn{1}{p{0.3427\tw}|}{\centering Startups and enterprises (Berlin)} \tabularnewline
\hline
\multicolumn{1}{|p{0.1422\tw}|}{\centering SE23-10} & \multicolumn{1}{p{0.0781\tw}|}{\centering 2023} & \multicolumn{1}{p{0.3640\tw}|}{\centering Software architect} & \multicolumn{1}{p{0.3427\tw}|}{\centering In-house at a learning-systems software company, plus freelance work} \tabularnewline
\hline
\multicolumn{1}{|p{0.1422\tw}|}{\centering SE23-11} & \multicolumn{1}{p{0.0781\tw}|}{\centering 2023} & \multicolumn{1}{p{0.3640\tw}|}{\centering Full-stack engineer (front-end focus)} & \multicolumn{1}{p{0.3427\tw}|}{\centering Freelance via project-based software firm} \tabularnewline
\hline
\multicolumn{1}{|p{0.1422\tw}|}{\centering SE23-12} & \multicolumn{1}{p{0.0781\tw}|}{\centering 2023} & \multicolumn{1}{p{0.3640\tw}|}{\centering Software engineer and architect} & \multicolumn{1}{p{0.3427\tw}|}{\centering Freelance; prior game industry and Big Tech} \tabularnewline
\hline
\multicolumn{1}{|p{0.1422\tw}|}{\centering SE23-13} & \multicolumn{1}{p{0.0781\tw}|}{\centering 2023} & \multicolumn{1}{p{0.3640\tw}|}{\centering Engagement manager (delivery and client relationship)} & \multicolumn{1}{p{0.3427\tw}|}{\centering Headquarters staff of a project-based software firm} \tabularnewline
\hline
\multicolumn{1}{|p{0.1422\tw}|}{\centering SE23-14} & \multicolumn{1}{p{0.0781\tw}|}{\centering 2023} & \multicolumn{1}{p{0.3640\tw}|}{\centering Software engineer} & \multicolumn{1}{p{0.3427\tw}|}{\centering Freelance via project-based software firm} \tabularnewline
\hline
\multicolumn{1}{|p{0.1422\tw}|}{\centering SE23-15} & \multicolumn{1}{p{0.0781\tw}|}{\centering 2023} & \multicolumn{1}{p{0.3640\tw}|}{\centering Product manager, former developer} & \multicolumn{1}{p{0.3427\tw}|}{\centering Freelance via project-based software firm; enterprise clients} \tabularnewline
\hline
\multicolumn{1}{|p{0.1422\tw}|}{\centering SE25-01} & \multicolumn{1}{p{0.0781\tw}|}{\centering 2025} & \multicolumn{1}{p{0.3640\tw}|}{\centering Senior product engineer; startup founder} & \multicolumn{1}{p{0.3427\tw}|}{\centering Biotech startup; own consumer startup} \tabularnewline
\hline
\multicolumn{1}{|p{0.1422\tw}|}{\centering SE25-02} & \multicolumn{1}{p{0.0781\tw}|}{\centering 2025} & \multicolumn{1}{p{0.3640\tw}|}{\centering Technical architect} & \multicolumn{1}{p{0.3427\tw}|}{\centering Freelance via project-based software firm} \tabularnewline
\hline
\multicolumn{1}{|p{0.1422\tw}|}{\centering SE25-03} & \multicolumn{1}{p{0.0781\tw}|}{\centering 2025} & \multicolumn{1}{p{0.3640\tw}|}{\centering Head of AI practice} & \multicolumn{1}{p{0.3427\tw}|}{\centering Small consulting firm} \tabularnewline
\hline
\multicolumn{1}{|p{0.1422\tw}|}{\centering SE25-04} & \multicolumn{1}{p{0.0781\tw}|}{\centering 2025} & \multicolumn{1}{p{0.3640\tw}|}{\centering Former head of product; agile transformation consultant} & \multicolumn{1}{p{0.3427\tw}|}{\centering Web3 startup; consulting} \tabularnewline
\hline
\multicolumn{1}{|p{0.1422\tw}|}{\centering SE25-05} & \multicolumn{1}{p{0.0781\tw}|}{\centering 2025} & \multicolumn{1}{p{0.3640\tw}|}{\centering AI and LLM consultant} & \multicolumn{1}{p{0.3427\tw}|}{\centering Own consulting company; clients from startups to Fortune 500} \tabularnewline
\hline
\multicolumn{1}{|p{0.1422\tw}|}{\centering SE25-06} & \multicolumn{1}{p{0.0781\tw}|}{\centering 2025} & \multicolumn{1}{p{0.3640\tw}|}{\centering Delivery executive (VP of customer success)} & \multicolumn{1}{p{0.3427\tw}|}{\centering Headquarters staff of a project-based software firm} \tabularnewline
\hline
\multicolumn{1}{|p{0.1422\tw}|}{\centering SE25-07} & \multicolumn{1}{p{0.0781\tw}|}{\centering 2025} & \multicolumn{1}{p{0.3640\tw}|}{\centering Software engineer (in-house)} & \multicolumn{1}{p{0.3427\tw}|}{\centering In-house at a legacy financial-services organization} \tabularnewline
\hline
\multicolumn{1}{|p{0.1422\tw}|}{\centering SE25-08} & \multicolumn{1}{p{0.0781\tw}|}{\centering 2025} & \multicolumn{1}{p{0.3640\tw}|}{\centering Product manager} & \multicolumn{1}{p{0.3427\tw}|}{\centering Small company} \tabularnewline
\hline
\multicolumn{1}{|p{0.1422\tw}|}{\centering SE25-09} & \multicolumn{1}{p{0.0781\tw}|}{\centering 2025} & \multicolumn{1}{p{0.3640\tw}|}{\centering Senior backend engineer} & \multicolumn{1}{p{0.3427\tw}|}{\centering In-house at an AI customer-service company (Berlin)} \tabularnewline
\hline
\multicolumn{1}{|p{0.1422\tw}|}{\centering SE25-10} & \multicolumn{1}{p{0.0781\tw}|}{\centering 2025} & \multicolumn{1}{p{0.3640\tw}|}{\centering Solutions architect for generative AI} & \multicolumn{1}{p{0.3427\tw}|}{\centering In-house at a learning-systems software company} \\*
\hline
\end{longtable}}

{\footnotesize\setlength{\tabcolsep}{4pt}\renewcommand{\arraystretch}{1.15}
\begin{longtable}{|p{0.1419\tw}|p{0.0779\tw}|p{0.3633\tw}|p{0.3438\tw}|}
\multicolumn{4}{@{}p{\tw}@{}}{\normalsize \textbf{\textit{UX designers}}}\\*[3pt]
\hline
\multicolumn{1}{|>{\columncolor[gray]{0.85}}p{0.1419\tw}|}{\centering \textbf{Participant code}} & \multicolumn{1}{>{\columncolor[gray]{0.85}}p{0.0779\tw}|}{\centering \textbf{Wave}} & \multicolumn{1}{>{\columncolor[gray]{0.85}}p{0.3633\tw}|}{\centering \textbf{Position and seniority}} & \multicolumn{1}{>{\columncolor[gray]{0.85}}p{0.3438\tw}|}{\centering \textbf{Organizational context}} \tabularnewline
\hline
\endfirsthead
\hline
\multicolumn{1}{|>{\columncolor[gray]{0.85}}p{0.1419\tw}|}{\centering \textbf{Participant code}} & \multicolumn{1}{>{\columncolor[gray]{0.85}}p{0.0779\tw}|}{\centering \textbf{Wave}} & \multicolumn{1}{>{\columncolor[gray]{0.85}}p{0.3633\tw}|}{\centering \textbf{Position and seniority}} & \multicolumn{1}{>{\columncolor[gray]{0.85}}p{0.3438\tw}|}{\centering \textbf{Organizational context}} \tabularnewline
\hline
\endhead
\multicolumn{1}{|p{0.1419\tw}|}{\centering UX23-01} & \multicolumn{1}{p{0.0779\tw}|}{\centering 2023} & \multicolumn{1}{p{0.3633\tw}|}{\centering Senior designer} & \multicolumn{1}{p{0.3438\tw}|}{\centering Large organization (1,000--10,000 employees)} \tabularnewline
\hline
\multicolumn{1}{|p{0.1419\tw}|}{\centering UX23-02} & \multicolumn{1}{p{0.0779\tw}|}{\centering 2023} & \multicolumn{1}{p{0.3633\tw}|}{\centering Digital and product designer} & \multicolumn{1}{p{0.3438\tw}|}{\centering Large organization (1,000--10,000 employees)} \tabularnewline
\hline
\multicolumn{1}{|p{0.1419\tw}|}{\centering UX23-03} & \multicolumn{1}{p{0.0779\tw}|}{\centering 2023} & \multicolumn{1}{p{0.3633\tw}|}{\centering Designer, recent graduate} & \multicolumn{1}{p{0.3438\tw}|}{\centering Small startup (fewer than 50 employees)} \tabularnewline
\hline
\multicolumn{1}{|p{0.1419\tw}|}{\centering UX23-04} & \multicolumn{1}{p{0.0779\tw}|}{\centering 2023} & \multicolumn{1}{p{0.3633\tw}|}{\centering Product designer} & \multicolumn{1}{p{0.3438\tw}|}{\centering Small startup (fewer than 50 employees)} \tabularnewline
\hline
\multicolumn{1}{|p{0.1419\tw}|}{\centering UX23-05} & \multicolumn{1}{p{0.0779\tw}|}{\centering 2023} & \multicolumn{1}{p{0.3633\tw}|}{\centering Product designer} & \multicolumn{1}{p{0.3438\tw}|}{\centering Large enterprise (more than 10,000 employees)} \tabularnewline
\hline
\multicolumn{1}{|p{0.1419\tw}|}{\centering UX23-06} & \multicolumn{1}{p{0.0779\tw}|}{\centering 2023} & \multicolumn{1}{p{0.3633\tw}|}{\centering Designer} & \multicolumn{1}{p{0.3438\tw}|}{\centering Large enterprise (more than 10,000 employees)} \tabularnewline
\hline
\multicolumn{1}{|p{0.1419\tw}|}{\centering UX23-07} & \multicolumn{1}{p{0.0779\tw}|}{\centering 2023} & \multicolumn{1}{p{0.3633\tw}|}{\centering Designer and researcher} & \multicolumn{1}{p{0.3438\tw}|}{\centering Large enterprise (more than 10,000 employees)} \tabularnewline
\hline
\multicolumn{1}{|p{0.1419\tw}|}{\centering UX23-08} & \multicolumn{1}{p{0.0779\tw}|}{\centering 2023} & \multicolumn{1}{p{0.3633\tw}|}{\centering UX/UI designer} & \multicolumn{1}{p{0.3438\tw}|}{\centering Large enterprise (more than 10,000 employees)} \tabularnewline
\hline
\multicolumn{1}{|p{0.1419\tw}|}{\centering UX23-09} & \multicolumn{1}{p{0.0779\tw}|}{\centering 2023} & \multicolumn{1}{p{0.3633\tw}|}{\centering Gaming UI/UX designer} & \multicolumn{1}{p{0.3438\tw}|}{\centering Large enterprise (more than 10,000 employees)} \tabularnewline
\hline
\multicolumn{1}{|p{0.1419\tw}|}{\centering UX23-10} & \multicolumn{1}{p{0.0779\tw}|}{\centering 2023} & \multicolumn{1}{p{0.3633\tw}|}{\centering Product/UX designer} & \multicolumn{1}{p{0.3438\tw}|}{\centering Large organization (1,000--10,000 employees)} \tabularnewline
\hline
\multicolumn{1}{|p{0.1419\tw}|}{\centering UX23-11} & \multicolumn{1}{p{0.0779\tw}|}{\centering 2023} & \multicolumn{1}{p{0.3633\tw}|}{\centering UX and product designer} & \multicolumn{1}{p{0.3438\tw}|}{\centering Large enterprise (more than 10,000 employees)} \tabularnewline
\hline
\multicolumn{1}{|p{0.1419\tw}|}{\centering UX23-12} & \multicolumn{1}{p{0.0779\tw}|}{\centering 2023} & \multicolumn{1}{p{0.3633\tw}|}{\centering Digital strategist and UX designer} & \multicolumn{1}{p{0.3438\tw}|}{\centering Small startup (fewer than 50 employees)} \tabularnewline
\hline
\multicolumn{1}{|p{0.1419\tw}|}{\centering UX23-13} & \multicolumn{1}{p{0.0779\tw}|}{\centering 2023} & \multicolumn{1}{p{0.3633\tw}|}{\centering UX designer and researcher} & \multicolumn{1}{p{0.3438\tw}|}{\centering Large organization (1,000--10,000 employees)} \tabularnewline
\hline
\multicolumn{1}{|p{0.1419\tw}|}{\centering UX23-14} & \multicolumn{1}{p{0.0779\tw}|}{\centering 2023} & \multicolumn{1}{p{0.3633\tw}|}{\centering UI/UX designer} & \multicolumn{1}{p{0.3438\tw}|}{\centering Large enterprise (more than 10,000 employees)} \tabularnewline
\hline
\multicolumn{1}{|p{0.1419\tw}|}{\centering UX23-15} & \multicolumn{1}{p{0.0779\tw}|}{\centering 2023} & \multicolumn{1}{p{0.3633\tw}|}{\centering Designer (part-time) and HCI graduate student} & \multicolumn{1}{p{0.3438\tw}|}{\centering Large enterprise (more than 10,000 employees)} \tabularnewline
\hline
\multicolumn{1}{|p{0.1419\tw}|}{\centering UX23-16} & \multicolumn{1}{p{0.0779\tw}|}{\centering 2023} & \multicolumn{1}{p{0.3633\tw}|}{\centering UX designer} & \multicolumn{1}{p{0.3438\tw}|}{\centering Large enterprise (more than 10,000 employees)} \tabularnewline
\hline
\multicolumn{1}{|p{0.1419\tw}|}{\centering UX23-17} & \multicolumn{1}{p{0.0779\tw}|}{\centering 2023} & \multicolumn{1}{p{0.3633\tw}|}{\centering Lead experience designer} & \multicolumn{1}{p{0.3438\tw}|}{\centering Large enterprise (more than 10,000 employees)} \tabularnewline
\hline
\multicolumn{1}{|p{0.1419\tw}|}{\centering UX23-18} & \multicolumn{1}{p{0.0779\tw}|}{\centering 2023} & \multicolumn{1}{p{0.3633\tw}|}{\centering Product and UX designer} & \multicolumn{1}{p{0.3438\tw}|}{\centering Large organization (1,000--10,000 employees)} \tabularnewline
\hline
\multicolumn{1}{|p{0.1419\tw}|}{\centering UX23-19} & \multicolumn{1}{p{0.0779\tw}|}{\centering 2023} & \multicolumn{1}{p{0.3633\tw}|}{\centering Product and UX designer} & \multicolumn{1}{p{0.3438\tw}|}{\centering Small startup (fewer than 50 employees)} \tabularnewline
\hline
\multicolumn{1}{|p{0.1419\tw}|}{\centering UX23-20} & \multicolumn{1}{p{0.0779\tw}|}{\centering 2023} & \multicolumn{1}{p{0.3633\tw}|}{\centering Product designer} & \multicolumn{1}{p{0.3438\tw}|}{\centering Medium organization (500--1,000 employees)} \tabularnewline
\hline
\multicolumn{1}{|p{0.1419\tw}|}{\centering UX25-01} & \multicolumn{1}{p{0.0779\tw}|}{\centering 2025} & \multicolumn{1}{p{0.3633\tw}|}{\centering Sole designer, also front-end work} & \multicolumn{1}{p{0.3438\tw}|}{\centering Series A startup} \tabularnewline
\hline
\multicolumn{1}{|p{0.1419\tw}|}{\centering UX25-02} & \multicolumn{1}{p{0.0779\tw}|}{\centering 2025} & \multicolumn{1}{p{0.3633\tw}|}{\centering Designer-developer (engineering tools)} & \multicolumn{1}{p{0.3438\tw}|}{\centering Big Tech} \tabularnewline
\hline
\multicolumn{1}{|p{0.1419\tw}|}{\centering UX25-03} & \multicolumn{1}{p{0.0779\tw}|}{\centering 2025} & \multicolumn{1}{p{0.3633\tw}|}{\centering Interaction designer and developer} & \multicolumn{1}{p{0.3438\tw}|}{\centering Startup} \tabularnewline
\hline
\multicolumn{1}{|p{0.1419\tw}|}{\centering UX25-04} & \multicolumn{1}{p{0.0779\tw}|}{\centering 2025} & \multicolumn{1}{p{0.3633\tw}|}{\centering Designer leading in-house AI adoption} & \multicolumn{1}{p{0.3438\tw}|}{\centering Large enterprise (in-house)} \tabularnewline
\hline
\multicolumn{1}{|p{0.1419\tw}|}{\centering UX25-05} & \multicolumn{1}{p{0.0779\tw}|}{\centering 2025} & \multicolumn{1}{p{0.3633\tw}|}{\centering Designer} & \multicolumn{1}{p{0.3438\tw}|}{\centering Large software company} \tabularnewline
\hline
\multicolumn{1}{|p{0.1419\tw}|}{\centering UX25-06} & \multicolumn{1}{p{0.0779\tw}|}{\centering 2025} & \multicolumn{1}{p{0.3633\tw}|}{\centering Designer, enterprise products} & \multicolumn{1}{p{0.3438\tw}|}{\centering Big Tech} \tabularnewline
\hline
\multicolumn{1}{|p{0.1419\tw}|}{\centering UX25-07} & \multicolumn{1}{p{0.0779\tw}|}{\centering 2025} & \multicolumn{1}{p{0.3633\tw}|}{\centering Design-trained product manager; HCI graduate student} & \multicolumn{1}{p{0.3438\tw}|}{\centering Startups (internships); university} \tabularnewline
\hline
\multicolumn{1}{|p{0.1419\tw}|}{\centering UX25-08} & \multicolumn{1}{p{0.0779\tw}|}{\centering 2025} & \multicolumn{1}{p{0.3633\tw}|}{\centering AI designer and AI strategist} & \multicolumn{1}{p{0.3438\tw}|}{\centering Large enterprise (healthcare technology)} \tabularnewline
\hline
\multicolumn{1}{|p{0.1419\tw}|}{\centering UX25-09} & \multicolumn{1}{p{0.0779\tw}|}{\centering 2025} & \multicolumn{1}{p{0.3633\tw}|}{\centering Design manager} & \multicolumn{1}{p{0.3438\tw}|}{\centering Big Tech} \tabularnewline
\hline
\multicolumn{1}{|p{0.1419\tw}|}{\centering UX25-10} & \multicolumn{1}{p{0.0779\tw}|}{\centering 2025} & \multicolumn{1}{p{0.3633\tw}|}{\centering Designer} & \multicolumn{1}{p{0.3438\tw}|}{\centering Large organization (1,000--10,000 employees)} \tabularnewline
\hline
\multicolumn{1}{|p{0.1419\tw}|}{\centering UX25-11} & \multicolumn{1}{p{0.0779\tw}|}{\centering 2025} & \multicolumn{1}{p{0.3633\tw}|}{\centering Founder leading product design} & \multicolumn{1}{p{0.3438\tw}|}{\centering Big Tech; own consumer AI startup} \tabularnewline
\hline
\multicolumn{1}{|p{0.1419\tw}|}{\centering UX25-12} & \multicolumn{1}{p{0.0779\tw}|}{\centering 2025} & \multicolumn{1}{p{0.3633\tw}|}{\centering Designer-developer (web interfaces)} & \multicolumn{1}{p{0.3438\tw}|}{\centering Large enterprise (hardware)} \tabularnewline
\hline
\multicolumn{1}{|p{0.1419\tw}|}{\centering UX25-13} & \multicolumn{1}{p{0.0779\tw}|}{\centering 2025} & \multicolumn{1}{p{0.3633\tw}|}{\centering Junior UX designer and student design coach} & \multicolumn{1}{p{0.3438\tw}|}{\centering Student design agency} \tabularnewline
\hline
\multicolumn{1}{|p{0.1419\tw}|}{\centering UX25-14} & \multicolumn{1}{p{0.0779\tw}|}{\centering 2025} & \multicolumn{1}{p{0.3633\tw}|}{\centering Interaction designer, head of change} & \multicolumn{1}{p{0.3438\tw}|}{\centering Startup} \tabularnewline
\hline
\multicolumn{1}{|p{0.1419\tw}|}{\centering UX25-15} & \multicolumn{1}{p{0.0779\tw}|}{\centering 2025} & \multicolumn{1}{p{0.3633\tw}|}{\centering Design-trained product manager} & \multicolumn{1}{p{0.3438\tw}|}{\centering Startups} \tabularnewline
\hline
\multicolumn{1}{|p{0.1419\tw}|}{\centering UX25-16} & \multicolumn{1}{p{0.0779\tw}|}{\centering 2025} & \multicolumn{1}{p{0.3633\tw}|}{\centering Design researcher (enterprise workflows)} & \multicolumn{1}{p{0.3438\tw}|}{\centering Large enterprise} \tabularnewline
\hline
\multicolumn{1}{|p{0.1419\tw}|}{\centering UX25-17} & \multicolumn{1}{p{0.0779\tw}|}{\centering 2025} & \multicolumn{1}{p{0.3633\tw}|}{\centering Design researcher (doctoral, immersive technology)} & \multicolumn{1}{p{0.3438\tw}|}{\centering University} \tabularnewline
\hline
\multicolumn{1}{|p{0.1419\tw}|}{\centering UX25-18} & \multicolumn{1}{p{0.0779\tw}|}{\centering 2025} & \multicolumn{1}{p{0.3633\tw}|}{\centering Design researcher (doctoral); former UI designer and developer} & \multicolumn{1}{p{0.3438\tw}|}{\centering University} \tabularnewline
\hline
\multicolumn{1}{|p{0.1419\tw}|}{\centering UX25-19} & \multicolumn{1}{p{0.0779\tw}|}{\centering 2025} & \multicolumn{1}{p{0.3633\tw}|}{\centering Senior design specialist} & \multicolumn{1}{p{0.3438\tw}|}{\centering Large enterprise (publishing)} \tabularnewline
\hline
\multicolumn{1}{|p{0.1419\tw}|}{\centering UX25-20} & \multicolumn{1}{p{0.0779\tw}|}{\centering 2025} & \multicolumn{1}{p{0.3633\tw}|}{\centering Designer-developer} & \multicolumn{1}{p{0.3438\tw}|}{\centering Medium organization (500--1,000 employees)} \tabularnewline
\hline
\multicolumn{1}{|p{0.1419\tw}|}{\centering UX25-21} & \multicolumn{1}{p{0.0779\tw}|}{\centering 2025} & \multicolumn{1}{p{0.3633\tw}|}{\centering UX consultant} & \multicolumn{1}{p{0.3438\tw}|}{\centering Consultancy} \tabularnewline
\hline
\multicolumn{1}{|p{0.1419\tw}|}{\centering UX25-22} & \multicolumn{1}{p{0.0779\tw}|}{\centering 2025} & \multicolumn{1}{p{0.3633\tw}|}{\centering UX/UI designer} & \multicolumn{1}{p{0.3438\tw}|}{\centering Large enterprise (more than 10,000 employees)} \\*
\hline
\end{longtable}}

{\footnotesize\setlength{\tabcolsep}{4pt}\renewcommand{\arraystretch}{1.15}
\begin{longtable}{|p{0.1419\tw}|p{0.0779\tw}|p{0.3633\tw}|p{0.3438\tw}|}
\multicolumn{4}{@{}p{\tw}@{}}{\normalsize \textbf{\textit{Journalists}}}\\*[3pt]
\hline
\multicolumn{1}{|>{\columncolor[gray]{0.85}}p{0.1419\tw}|}{\centering \textbf{Participant code}} & \multicolumn{1}{>{\columncolor[gray]{0.85}}p{0.0779\tw}|}{\centering \textbf{Wave}} & \multicolumn{1}{>{\columncolor[gray]{0.85}}p{0.3633\tw}|}{\centering \textbf{Position and seniority}} & \multicolumn{1}{>{\columncolor[gray]{0.85}}p{0.3438\tw}|}{\centering \textbf{Organizational context}} \tabularnewline
\hline
\endfirsthead
\hline
\multicolumn{1}{|>{\columncolor[gray]{0.85}}p{0.1419\tw}|}{\centering \textbf{Participant code}} & \multicolumn{1}{>{\columncolor[gray]{0.85}}p{0.0779\tw}|}{\centering \textbf{Wave}} & \multicolumn{1}{>{\columncolor[gray]{0.85}}p{0.3633\tw}|}{\centering \textbf{Position and seniority}} & \multicolumn{1}{>{\columncolor[gray]{0.85}}p{0.3438\tw}|}{\centering \textbf{Organizational context}} \tabularnewline
\hline
\endhead
\multicolumn{1}{|p{0.1419\tw}|}{\centering J23-01} & \multicolumn{1}{p{0.0779\tw}|}{\centering 2023} & \multicolumn{1}{p{0.3633\tw}|}{\centering Senior manager and editor} & \multicolumn{1}{p{0.3438\tw}|}{\centering Leading regional news organization with an in-house AI team; took part in designing newsroom AI tools} \tabularnewline
\hline
\multicolumn{1}{|p{0.1419\tw}|}{\centering J23-02} & \multicolumn{1}{p{0.0779\tw}|}{\centering 2023} & \multicolumn{1}{p{0.3633\tw}|}{\centering Senior manager} & \multicolumn{1}{p{0.3438\tw}|}{\centering Leading regional news organization with an in-house AI team; used newsroom AI tools in reporting} \tabularnewline
\hline
\multicolumn{1}{|p{0.1419\tw}|}{\centering J23-03} & \multicolumn{1}{p{0.0779\tw}|}{\centering 2023} & \multicolumn{1}{p{0.3633\tw}|}{\centering Senior manager and editor} & \multicolumn{1}{p{0.3438\tw}|}{\centering Leading regional news organization with an in-house AI team; took part in designing newsroom AI tools} \tabularnewline
\hline
\multicolumn{1}{|p{0.1419\tw}|}{\centering J23-04} & \multicolumn{1}{p{0.0779\tw}|}{\centering 2023} & \multicolumn{1}{p{0.3633\tw}|}{\centering Senior journalist} & \multicolumn{1}{p{0.3438\tw}|}{\centering Leading regional news organization with an in-house AI team; used newsroom AI tools in reporting} \tabularnewline
\hline
\multicolumn{1}{|p{0.1419\tw}|}{\centering J23-05} & \multicolumn{1}{p{0.0779\tw}|}{\centering 2023} & \multicolumn{1}{p{0.3633\tw}|}{\centering Editor} & \multicolumn{1}{p{0.3438\tw}|}{\centering Leading regional news organization with an in-house AI team; took part in designing newsroom AI tools} \tabularnewline
\hline
\multicolumn{1}{|p{0.1419\tw}|}{\centering J23-06} & \multicolumn{1}{p{0.0779\tw}|}{\centering 2023} & \multicolumn{1}{p{0.3633\tw}|}{\centering Mid-career journalist} & \multicolumn{1}{p{0.3438\tw}|}{\centering Leading regional news organization with an in-house AI team; took part in designing newsroom AI tools} \tabularnewline
\hline
\multicolumn{1}{|p{0.1419\tw}|}{\centering J23-07} & \multicolumn{1}{p{0.0779\tw}|}{\centering 2023} & \multicolumn{1}{p{0.3633\tw}|}{\centering Mid-career journalist} & \multicolumn{1}{p{0.3438\tw}|}{\centering Leading regional news organization with an in-house AI team; took part in designing newsroom AI tools} \tabularnewline
\hline
\multicolumn{1}{|p{0.1419\tw}|}{\centering J23-08} & \multicolumn{1}{p{0.0779\tw}|}{\centering 2023} & \multicolumn{1}{p{0.3633\tw}|}{\centering Senior manager and editor} & \multicolumn{1}{p{0.3438\tw}|}{\centering Leading regional news organization with an in-house AI team; took part in designing newsroom AI tools} \tabularnewline
\hline
\multicolumn{1}{|p{0.1419\tw}|}{\centering J23-09} & \multicolumn{1}{p{0.0779\tw}|}{\centering 2023} & \multicolumn{1}{p{0.3633\tw}|}{\centering Early-career journalist} & \multicolumn{1}{p{0.3438\tw}|}{\centering Leading regional news organization with an in-house AI team; used newsroom AI tools in reporting} \tabularnewline
\hline
\multicolumn{1}{|p{0.1419\tw}|}{\centering J23-10} & \multicolumn{1}{p{0.0779\tw}|}{\centering 2023} & \multicolumn{1}{p{0.3633\tw}|}{\centering Early-career journalist} & \multicolumn{1}{p{0.3438\tw}|}{\centering Leading regional news organization with an in-house AI team; used newsroom AI tools in reporting} \tabularnewline
\hline
\multicolumn{1}{|p{0.1419\tw}|}{\centering J23-11} & \multicolumn{1}{p{0.0779\tw}|}{\centering 2023} & \multicolumn{1}{p{0.3633\tw}|}{\centering Early-career journalist} & \multicolumn{1}{p{0.3438\tw}|}{\centering Leading regional news organization with an in-house AI team; took part in designing newsroom AI tools} \tabularnewline
\hline
\multicolumn{1}{|p{0.1419\tw}|}{\centering J23-12} & \multicolumn{1}{p{0.0779\tw}|}{\centering 2023} & \multicolumn{1}{p{0.3633\tw}|}{\centering Early-career journalist} & \multicolumn{1}{p{0.3438\tw}|}{\centering Leading regional news organization with an in-house AI team; used newsroom AI tools in reporting} \tabularnewline
\hline
\multicolumn{1}{|p{0.1419\tw}|}{\centering J23-13} & \multicolumn{1}{p{0.0779\tw}|}{\centering 2023} & \multicolumn{1}{p{0.3633\tw}|}{\centering Mid-career journalist} & \multicolumn{1}{p{0.3438\tw}|}{\centering Leading regional news organization with an in-house AI team; used newsroom AI tools in reporting} \tabularnewline
\hline
\multicolumn{1}{|p{0.1419\tw}|}{\centering J23-14} & \multicolumn{1}{p{0.0779\tw}|}{\centering 2023} & \multicolumn{1}{p{0.3633\tw}|}{\centering Mid-career journalist} & \multicolumn{1}{p{0.3438\tw}|}{\centering Leading regional news organization with an in-house AI team; took part in designing newsroom AI tools} \tabularnewline
\hline
\multicolumn{1}{|p{0.1419\tw}|}{\centering J23-15} & \multicolumn{1}{p{0.0779\tw}|}{\centering 2023} & \multicolumn{1}{p{0.3633\tw}|}{\centering Early-career journalist} & \multicolumn{1}{p{0.3438\tw}|}{\centering Leading regional news organization with an in-house AI team; took part in designing newsroom AI tools} \tabularnewline
\hline
\multicolumn{1}{|p{0.1419\tw}|}{\centering J23-16} & \multicolumn{1}{p{0.0779\tw}|}{\centering 2023} & \multicolumn{1}{p{0.3633\tw}|}{\centering Early-career journalist} & \multicolumn{1}{p{0.3438\tw}|}{\centering Leading regional news organization with an in-house AI team; took part in designing newsroom AI tools} \tabularnewline
\hline
\multicolumn{1}{|p{0.1419\tw}|}{\centering J23-17} & \multicolumn{1}{p{0.0779\tw}|}{\centering 2023} & \multicolumn{1}{p{0.3633\tw}|}{\centering Early-career journalist} & \multicolumn{1}{p{0.3438\tw}|}{\centering Leading regional news organization with an in-house AI team; used newsroom AI tools in reporting} \tabularnewline
\hline
\multicolumn{1}{|p{0.1419\tw}|}{\centering J23-18} & \multicolumn{1}{p{0.0779\tw}|}{\centering 2023} & \multicolumn{1}{p{0.3633\tw}|}{\centering Mid-career journalist} & \multicolumn{1}{p{0.3438\tw}|}{\centering News organization with digital news production} \tabularnewline
\hline
\multicolumn{1}{|p{0.1419\tw}|}{\centering J23-19} & \multicolumn{1}{p{0.0779\tw}|}{\centering 2023} & \multicolumn{1}{p{0.3633\tw}|}{\centering Mid-career journalist} & \multicolumn{1}{p{0.3438\tw}|}{\centering News organization with digital news production} \tabularnewline
\hline
\multicolumn{1}{|p{0.1419\tw}|}{\centering J23-20} & \multicolumn{1}{p{0.0779\tw}|}{\centering 2023} & \multicolumn{1}{p{0.3633\tw}|}{\centering Early-career journalist} & \multicolumn{1}{p{0.3438\tw}|}{\centering News organization with digital news production} \tabularnewline
\hline
\multicolumn{1}{|p{0.1419\tw}|}{\centering J23-21} & \multicolumn{1}{p{0.0779\tw}|}{\centering 2023} & \multicolumn{1}{p{0.3633\tw}|}{\centering Early-career journalist} & \multicolumn{1}{p{0.3438\tw}|}{\centering News organization with digital news production} \tabularnewline
\hline
\multicolumn{1}{|p{0.1419\tw}|}{\centering J23-22} & \multicolumn{1}{p{0.0779\tw}|}{\centering 2023} & \multicolumn{1}{p{0.3633\tw}|}{\centering Early-career journalist} & \multicolumn{1}{p{0.3438\tw}|}{\centering News organization with digital news production} \tabularnewline
\hline
\multicolumn{1}{|p{0.1419\tw}|}{\centering J23-23} & \multicolumn{1}{p{0.0779\tw}|}{\centering 2023} & \multicolumn{1}{p{0.3633\tw}|}{\centering Mid-career journalist} & \multicolumn{1}{p{0.3438\tw}|}{\centering News organization with digital news production} \tabularnewline
\hline
\multicolumn{1}{|p{0.1419\tw}|}{\centering J23-24} & \multicolumn{1}{p{0.0779\tw}|}{\centering 2023} & \multicolumn{1}{p{0.3633\tw}|}{\centering Early-career journalist} & \multicolumn{1}{p{0.3438\tw}|}{\centering News organization with digital news production} \tabularnewline
\hline
\multicolumn{1}{|p{0.1419\tw}|}{\centering J23-25} & \multicolumn{1}{p{0.0779\tw}|}{\centering 2023} & \multicolumn{1}{p{0.3633\tw}|}{\centering Mid-career journalist} & \multicolumn{1}{p{0.3438\tw}|}{\centering News organization with digital news production} \tabularnewline
\hline
\multicolumn{1}{|p{0.1419\tw}|}{\centering J23-26} & \multicolumn{1}{p{0.0779\tw}|}{\centering 2023} & \multicolumn{1}{p{0.3633\tw}|}{\centering Early-career journalist} & \multicolumn{1}{p{0.3438\tw}|}{\centering News organization with digital news production} \tabularnewline
\hline
\multicolumn{1}{|p{0.1419\tw}|}{\centering J25-01} & \multicolumn{1}{p{0.0779\tw}|}{\centering 2025} & \multicolumn{1}{p{0.3633\tw}|}{\centering Senior manager and editor} & \multicolumn{1}{p{0.3438\tw}|}{\centering Leading regional news organization with an in-house AI team; took part in newsroom GenAI strategy or development planning} \tabularnewline
\hline
\multicolumn{1}{|p{0.1419\tw}|}{\centering J25-02} & \multicolumn{1}{p{0.0779\tw}|}{\centering 2025} & \multicolumn{1}{p{0.3633\tw}|}{\centering Senior manager and editor} & \multicolumn{1}{p{0.3438\tw}|}{\centering Leading regional news organization with an in-house AI team; took part in newsroom GenAI strategy or development planning} \tabularnewline
\hline
\multicolumn{1}{|p{0.1419\tw}|}{\centering J25-03} & \multicolumn{1}{p{0.0779\tw}|}{\centering 2025} & \multicolumn{1}{p{0.3633\tw}|}{\centering Senior manager and editor} & \multicolumn{1}{p{0.3438\tw}|}{\centering Leading regional news organization with an in-house AI team; took part in newsroom GenAI strategy or development planning} \tabularnewline
\hline
\multicolumn{1}{|p{0.1419\tw}|}{\centering J25-04} & \multicolumn{1}{p{0.0779\tw}|}{\centering 2025} & \multicolumn{1}{p{0.3633\tw}|}{\centering Senior editor} & \multicolumn{1}{p{0.3438\tw}|}{\centering Leading regional news organization with an in-house AI team; took part in newsroom GenAI strategy or development planning} \tabularnewline
\hline
\multicolumn{1}{|p{0.1419\tw}|}{\centering J25-05} & \multicolumn{1}{p{0.0779\tw}|}{\centering 2025} & \multicolumn{1}{p{0.3633\tw}|}{\centering Senior editor} & \multicolumn{1}{p{0.3438\tw}|}{\centering Leading regional news organization with an in-house AI team; took part in newsroom GenAI strategy or development planning} \tabularnewline
\hline
\multicolumn{1}{|p{0.1419\tw}|}{\centering J25-06} & \multicolumn{1}{p{0.0779\tw}|}{\centering 2025} & \multicolumn{1}{p{0.3633\tw}|}{\centering Senior Editor} & \multicolumn{1}{p{0.3438\tw}|}{\centering Leading regional news organization with an in-house AI team; used GenAI tools in daily newswork} \tabularnewline
\hline
\multicolumn{1}{|p{0.1419\tw}|}{\centering J25-07} & \multicolumn{1}{p{0.0779\tw}|}{\centering 2025} & \multicolumn{1}{p{0.3633\tw}|}{\centering Editor} & \multicolumn{1}{p{0.3438\tw}|}{\centering Leading regional news organization with an in-house AI team; took part in newsroom GenAI strategy or development planning} \tabularnewline
\hline
\multicolumn{1}{|p{0.1419\tw}|}{\centering J25-08} & \multicolumn{1}{p{0.0779\tw}|}{\centering 2025} & \multicolumn{1}{p{0.3633\tw}|}{\centering Senior editor} & \multicolumn{1}{p{0.3438\tw}|}{\centering Leading regional news organization with an in-house AI team; used GenAI tools in daily newswork} \tabularnewline
\hline
\multicolumn{1}{|p{0.1419\tw}|}{\centering J25-09} & \multicolumn{1}{p{0.0779\tw}|}{\centering 2025} & \multicolumn{1}{p{0.3633\tw}|}{\centering Editor} & \multicolumn{1}{p{0.3438\tw}|}{\centering Leading regional news organization with an in-house AI team; used GenAI tools in daily newswork} \tabularnewline
\hline
\multicolumn{1}{|p{0.1419\tw}|}{\centering J25-10} & \multicolumn{1}{p{0.0779\tw}|}{\centering 2025} & \multicolumn{1}{p{0.3633\tw}|}{\centering Early-career journalist} & \multicolumn{1}{p{0.3438\tw}|}{\centering Leading regional news organization with an in-house AI team; used GenAI tools in daily newswork} \tabularnewline
\hline
\multicolumn{1}{|p{0.1419\tw}|}{\centering J25-11} & \multicolumn{1}{p{0.0779\tw}|}{\centering 2025} & \multicolumn{1}{p{0.3633\tw}|}{\centering Early-career journalist} & \multicolumn{1}{p{0.3438\tw}|}{\centering Leading regional news organization with an in-house AI team; used GenAI tools in daily newswork} \tabularnewline
\hline
\multicolumn{1}{|p{0.1419\tw}|}{\centering J25-12} & \multicolumn{1}{p{0.0779\tw}|}{\centering 2025} & \multicolumn{1}{p{0.3633\tw}|}{\centering Early-career journalist} & \multicolumn{1}{p{0.3438\tw}|}{\centering Leading regional news organization with an in-house AI team;used GenAI tools in daily newswork} \tabularnewline
\hline
\multicolumn{1}{|p{0.1419\tw}|}{\centering J25-13} & \multicolumn{1}{p{0.0779\tw}|}{\centering 2025} & \multicolumn{1}{p{0.3633\tw}|}{\centering Editor and mid-career journalist} & \multicolumn{1}{p{0.3438\tw}|}{\centering Leading regional news organization with an in-house AI team;took part in newsroom GenAI strategy or development planning} \tabularnewline
\hline
\multicolumn{1}{|p{0.1419\tw}|}{\centering J25-14} & \multicolumn{1}{p{0.0779\tw}|}{\centering 2025} & \multicolumn{1}{p{0.3633\tw}|}{\centering Senior Editor and mid-career journalist} & \multicolumn{1}{p{0.3438\tw}|}{\centering Leading regional news organization with an in-house AI team; used GenAI tools in daily newswork} \tabularnewline
\hline
\multicolumn{1}{|p{0.1419\tw}|}{\centering J25-15} & \multicolumn{1}{p{0.0779\tw}|}{\centering 2025} & \multicolumn{1}{p{0.3633\tw}|}{\centering Early-career journalist} & \multicolumn{1}{p{0.3438\tw}|}{\centering Leading regional news organization with an in-house AI team; took part in newsroom GenAI strategy or development planning} \tabularnewline
\hline
\multicolumn{1}{|p{0.1419\tw}|}{\centering J25-16} & \multicolumn{1}{p{0.0779\tw}|}{\centering 2025} & \multicolumn{1}{p{0.3633\tw}|}{\centering Early-career journalist} & \multicolumn{1}{p{0.3438\tw}|}{\centering Leading regional news organization with an in-house AI team;used GenAI tools in daily newswork} \tabularnewline
\hline
\multicolumn{1}{|p{0.1419\tw}|}{\centering J25-17} & \multicolumn{1}{p{0.0779\tw}|}{\centering 2025} & \multicolumn{1}{p{0.3633\tw}|}{\centering Early-career journalist} & \multicolumn{1}{p{0.3438\tw}|}{\centering Leading regional news organization with an in-house AI team; used GenAI tools in daily newswork} \tabularnewline
\hline
\multicolumn{1}{|p{0.1419\tw}|}{\centering J25-18} & \multicolumn{1}{p{0.0779\tw}|}{\centering 2025} & \multicolumn{1}{p{0.3633\tw}|}{\centering Editor and early-career journalist} & \multicolumn{1}{p{0.3438\tw}|}{\centering Leading regional news organization with an in-house AI team; took part in newsroom GenAI strategy or development planning} \tabularnewline
\hline
\multicolumn{1}{|p{0.1419\tw}|}{\centering J25-19} & \multicolumn{1}{p{0.0779\tw}|}{\centering 2025} & \multicolumn{1}{p{0.3633\tw}|}{\centering Early-career journalist} & \multicolumn{1}{p{0.3438\tw}|}{\centering Regional news organization using GenAI in news production; used GenAI tools in daily newswork} \tabularnewline
\hline
\multicolumn{1}{|p{0.1419\tw}|}{\centering J25-20} & \multicolumn{1}{p{0.0779\tw}|}{\centering 2025} & \multicolumn{1}{p{0.3633\tw}|}{\centering Early-career journalist} & \multicolumn{1}{p{0.3438\tw}|}{\centering Regional news organization using GenAI in news production; used GenAI tools in daily newswork} \tabularnewline
\hline
\multicolumn{1}{|p{0.1419\tw}|}{\centering J25-21} & \multicolumn{1}{p{0.0779\tw}|}{\centering 2025} & \multicolumn{1}{p{0.3633\tw}|}{\centering Early-career journalist} & \multicolumn{1}{p{0.3438\tw}|}{\centering Regional news organization using GenAI in news production; used GenAI tools in daily newswork} \tabularnewline
\hline
\multicolumn{1}{|p{0.1419\tw}|}{\centering J25-22} & \multicolumn{1}{p{0.0779\tw}|}{\centering 2025} & \multicolumn{1}{p{0.3633\tw}|}{\centering Early-career journalist} & \multicolumn{1}{p{0.3438\tw}|}{\centering Regional news organization using GenAI in news production; used GenAI tools in daily newswork} \tabularnewline
\hline
\multicolumn{1}{|p{0.1419\tw}|}{\centering J25-23} & \multicolumn{1}{p{0.0779\tw}|}{\centering 2025} & \multicolumn{1}{p{0.3633\tw}|}{\centering Early-career journalist} & \multicolumn{1}{p{0.3438\tw}|}{\centering Regional news organization using GenAI in news production; used GenAI tools in daily newswork} \tabularnewline
\hline
\multicolumn{1}{|p{0.1419\tw}|}{\centering J25-24} & \multicolumn{1}{p{0.0779\tw}|}{\centering 2025} & \multicolumn{1}{p{0.3633\tw}|}{\centering Early-career journalist} & \multicolumn{1}{p{0.3438\tw}|}{\centering Regional news organization using GenAI in news production; used GenAI tools in daily newswork} \tabularnewline
\hline
\multicolumn{1}{|p{0.1419\tw}|}{\centering J25-25} & \multicolumn{1}{p{0.0779\tw}|}{\centering 2025} & \multicolumn{1}{p{0.3633\tw}|}{\centering Early-career journalist} & \multicolumn{1}{p{0.3438\tw}|}{\centering Regional news organization using GenAI in news production; used GenAI tools in daily newswork} \tabularnewline
\hline
\multicolumn{1}{|p{0.1419\tw}|}{\centering J25-26} & \multicolumn{1}{p{0.0779\tw}|}{\centering 2025} & \multicolumn{1}{p{0.3633\tw}|}{\centering Early-career journalist} & \multicolumn{1}{p{0.3438\tw}|}{\centering Regional news organization using GenAI in news production; used GenAI tools in daily newswork} \tabularnewline
\hline
\multicolumn{1}{|p{0.1419\tw}|}{\centering J25-27} & \multicolumn{1}{p{0.0779\tw}|}{\centering 2025} & \multicolumn{1}{p{0.3633\tw}|}{\centering Early-career journalist} & \multicolumn{1}{p{0.3438\tw}|}{\centering Regional news organization using GenAI in news production; used GenAI tools in daily newswork} \\*
\hline
\end{longtable}}

\noindent \textit{Note.} Participants with the same number in both waves are the same person: SE23-01 to SE23-10 correspond to SE25-01 to SE25-10, and J23-01 to J23-17 correspond to J25-01 to J25-17. No UX designer was interviewed in both waves.

{\footnotesize\setlength{\tabcolsep}{4pt}\renewcommand{\arraystretch}{1.15}
\begin{longtable}{|p{0.1101\tw}|p{0.1023\tw}|p{0.1880\tw}|p{0.1156\tw}|p{0.1658\tw}|p{0.2092\tw}|}
\multicolumn{6}{@{}p{\tw}@{}}{\normalsize \textbf{Table A5. Recruitment and Repeat Participation by Occupation and Wave}}\\*[3pt]
\hline
\multicolumn{1}{|p{0.1101\tw}|}{\raggedright } & \multicolumn{1}{p{0.1023\tw}|}{\raggedright \textbf{Interviews}} & \multicolumn{1}{p{0.1880\tw}|}{\raggedright \textbf{Recruitment channel and criteria}} & \multicolumn{1}{p{0.1156\tw}|}{\raggedright \textbf{Repeat participants}} & \multicolumn{1}{p{0.1658\tw}|}{\raggedright \textbf{Organizational context}} & \multicolumn{1}{p{0.2092\tw}|}{\raggedright \textbf{Interview focus}} \tabularnewline
\hline
\endfirsthead
\hline
\multicolumn{1}{|p{0.1101\tw}|}{\raggedright } & \multicolumn{1}{p{0.1023\tw}|}{\raggedright \textbf{Interviews}} & \multicolumn{1}{p{0.1880\tw}|}{\raggedright \textbf{Recruitment channel and criteria}} & \multicolumn{1}{p{0.1156\tw}|}{\raggedright \textbf{Repeat participants}} & \multicolumn{1}{p{0.1658\tw}|}{\raggedright \textbf{Organizational context}} & \multicolumn{1}{p{0.2092\tw}|}{\raggedright \textbf{Interview focus}} \tabularnewline
\hline
\endhead
\multicolumn{1}{|p{0.1101\tw}|}{\raggedright \textbf{Software engineers, 2023}} & \multicolumn{1}{p{0.1023\tw}|}{\raggedright 15 (Feb--Mar 2023)} & \multicolumn{1}{p{0.1880\tw}|}{\raggedright Occupational networks in project-based software organizations; purposive selection across hands-on engineering roles and delivery or client-facing roles} & \multicolumn{1}{p{0.1156\tw}|}{\raggedright 10 of 15 interviewed again in 2025} & \multicolumn{1}{p{0.1658\tw}|}{\raggedright Startups to large enterprises and consulting environments} & \multicolumn{1}{p{0.2092\tw}|}{\raggedright Everyday engineering work, occupational self-understanding, early experiences with GenAI coding tools} \tabularnewline
\hline
\multicolumn{1}{|p{0.1101\tw}|}{\raggedright \textbf{Software engineers, 2025}} & \multicolumn{1}{p{0.1023\tw}|}{\raggedright 10 (Feb--Mar 2025)} & \multicolumn{1}{p{0.1880\tw}|}{\raggedright 2023 participants interviewed again} & \multicolumn{1}{p{0.1156\tw}|}{\raggedright All 10 interviewed in 2023} & \multicolumn{1}{p{0.1658\tw}|}{\raggedright Startups to large enterprises and consulting environments} & \multicolumn{1}{p{0.2092\tw}|}{\raggedright AI-assisted development in daily workflows, review and disclosure practices around generated code, responsibility when generated code failed} \tabularnewline
\hline
\multicolumn{1}{|p{0.1101\tw}|}{\raggedright \textbf{UX designers, 2023}} & \multicolumn{1}{p{0.1023\tw}|}{\raggedright 20 (Apr--Jul 2023)} & \multicolumn{1}{p{0.1880\tw}|}{\raggedright Design-occupational communities and LinkedIn, with snowball referrals; purposive selection for seniority and organizational size} & \multicolumn{1}{p{0.1156\tw}|}{\raggedright None} & \multicolumn{1}{p{0.1658\tw}|}{\raggedright Small startups to enterprises with more than 10,000 employees, across Europe, the United States, and Asia} & \multicolumn{1}{p{0.2092\tw}|}{\raggedright Design workflows, self-understanding as user advocates, early assistive uses of GenAI} \tabularnewline
\hline
\multicolumn{1}{|p{0.1101\tw}|}{\raggedright \textbf{UX designers, 2025}} & \multicolumn{1}{p{0.1023\tw}|}{\raggedright 22 (Apr--Jun 2025)} & \multicolumn{1}{p{0.1880\tw}|}{\raggedright Screening questionnaire in online designer communities (50 responses); hands-on experience with at least one AI coding agent; diversity across roles, organizational sizes, and regions} & \multicolumn{1}{p{0.1156\tw}|}{\raggedright None} & \multicolumn{1}{p{0.1658\tw}|}{\raggedright Startups to Big Tech enterprises} & \multicolumn{1}{p{0.2092\tw}|}{\raggedright AI-assisted prototyping workflows, collaboration within teams, implications for the design occupation} \tabularnewline
\hline
\multicolumn{1}{|p{0.1101\tw}|}{\raggedright \textbf{Journalists, 2023}} & \multicolumn{1}{p{0.1023\tw}|}{\raggedright 26 (Apr--Jul 2023)} & \multicolumn{1}{p{0.1880\tw}|}{\raggedright Occupational contacts in newsrooms and journalism networks, with snowball referrals; purposive selection across newsroom roles and outlet types} & \multicolumn{1}{p{0.1156\tw}|}{\raggedright 17 of 26 interviewed again in 2025} & \multicolumn{1}{p{0.1658\tw}|}{\raggedright Leading regional news organization with an in-house AI team; news organizations with digital news production} & \multicolumn{1}{p{0.2092\tw}|}{\raggedright Public responsibilities, early and often informal GenAI experiments, concerns about accuracy and credibility} \tabularnewline
\hline
\multicolumn{1}{|p{0.1101\tw}|}{\raggedright \textbf{Journalists, 2025}} & \multicolumn{1}{p{0.1023\tw}|}{\raggedright 27 (Apr--Jul 2025)} & \multicolumn{1}{p{0.1880\tw}|}{\raggedright 2023 participants interviewed again, plus 10 new participants recruited through the same networks} & \multicolumn{1}{p{0.1156\tw}|}{\raggedright 17 interviewed in 2023} & \multicolumn{1}{p{0.1658\tw}|}{\raggedright Leading regional news organization with an in-house AI team; regional news organizations using GenAI in news production} & \multicolumn{1}{p{0.2092\tw}|}{\raggedright Verification and boundary-setting practices, newsroom AI policies and disclosure mechanisms, distribution of accountability across reporters, editors, and senior managers} \\*
\hline
\end{longtable}}

\noindent \textit{Note.} Repeat participants carry the same number in both waves (see the note under Table A4).

\subsection{Interview Protocol}

\noindent We used a semi-structured protocol across the three occupations and both waves. Interviews opened with the participant's work and occupational self-understanding, moved to their use of generative AI, and then to how competence and responsibility were established for AI-assisted work. The questions below served as a guide; the order and wording were adapted to each participant and occupation, and interviewers followed up on specific incidents the participant raised. Part 4 was used in the 2025 wave.

\medskip\noindent\textbf{\textit{Part 1. Work and expertise}}\nopagebreak

\noindent\hangindent=1.6em\hangafter=1 1. Please tell me about your work and what a typical project looks like.

\noindent\hangindent=1.6em\hangafter=1 2. What parts of your work require the expertise of someone in your profession?

\noindent\hangindent=1.6em\hangafter=1 3. How do others judge whether your work is good?

\noindent\hangindent=1.6em\hangafter=1 4. How do you know when a piece of work is ready to hand over or publish?

\noindent\hangindent=1.6em\hangafter=1 5. When something goes wrong with a piece of work, who is responsible?

\medskip\noindent\textbf{\textit{Part 2. Use of generative AI}}\nopagebreak

\noindent\hangindent=1.6em\hangafter=1 6. Which generative AI tools do you use in your work, and for what?

\noindent\hangindent=1.6em\hangafter=1 7. Can you describe a recent time you used one of these tools in your work?

\noindent\hangindent=1.6em\hangafter=1 8. Are there parts of your work you do not use these tools for? Why?

\noindent\hangindent=1.6em\hangafter=1 9. How has your use of these tools changed over time?

\noindent\hangindent=1.6em\hangafter=1 10. How do people in your organization view the use of these tools? Are there any rules about it?

\medskip\noindent\textbf{\textit{Part 3. Trust, review, and responsibility}}\nopagebreak

\noindent\hangindent=1.6em\hangafter=1 11. When you use AI in a piece of work, what makes you confident in the result?

\noindent\hangindent=1.6em\hangafter=1 12. How do you review work that you or a colleague produced with AI?

\noindent\hangindent=1.6em\hangafter=1 13. Do you tell others when AI was involved in your work? When, and to whom?

\noindent\hangindent=1.6em\hangafter=1 14. Has AI-assisted work ever turned out to be wrong in a way that mattered? What happened?

\noindent\hangindent=1.6em\hangafter=1 15. If AI-assisted work fails after it is delivered or published, who should be responsible?

\noindent\hangindent=1.6em\hangafter=1 16. What do you contribute that the tool cannot?

\noindent\hangindent=1.6em\hangafter=1 17. How can people outside your profession tell whether AI-assisted work from your profession can be trusted?

\medskip\noindent\textbf{\textit{Part 4. Change and outlook}}\nopagebreak

\noindent\hangindent=1.6em\hangafter=1 18. What has changed in how you and your colleagues work with AI compared with two years ago?

\noindent\hangindent=1.6em\hangafter=1 19. How has AI affected junior members of your profession and their development?

\noindent\hangindent=1.6em\hangafter=1 20. What do you think the future holds for your profession?

\medskip\noindent\textbf{\textit{Closing}}\nopagebreak

\noindent\hangindent=1.6em\hangafter=1 21. Is there anything else you would like to add?

\end{document}